\documentclass[aip,phf,reprint,amsmath,amssymb,floatfix]{revtex4-2}

\usepackage{graphicx}
\usepackage[normalem]{ulem}
\graphicspath{{figs/}}
\usepackage{booktabs}
\usepackage{float}
\usepackage{subfigure}

\usepackage{xcolor}
\usepackage{pgfplots}
\pgfplotsset{compat=1.18}
\usepackage{changepage}

\makeatletter
\newcommand*{\rom}[1]{\expandafter\@slowromancap\romannumeral #1@}
\makeatother

\usepackage{hyperref}
\usepackage{algorithm}
\usepackage{algpseudocode}
\def\beq{\begin{equation}}
\def\eeq{\end{equation}}

\begin{document}
\title{Time-Dependent Bipolar Scaling of the Layered Sleipner CO$_2$ Plume}

\author{Fatemeh Foroughirad}
\affiliation{Department of Mathematics, University of Mohaghegh Ardabili, Ardabil, Iran}
\author{Morteza Nattagh-Najafi}
\affiliation{Department of Physics, University of Mohaghegh Ardabili, Ardabil, Iran}
\author{Fernando Alonso-Marroquin}
\email{fernando@quantumfi.net }
%\affiliation{CIPR, King Fahd University of Petroleum and Minerals, Dhahran, 31261, Kingdom of Saudi Arabia}
\affiliation{QuantumFI, Katoomba, 2780, Australia}


%\tableofcontents
\begin{abstract}
We derive Hyper--Barenblatt similarity solutions for localized, prescribed injection in a nonlinear porous-medium model of CO$_2$ plume thickness and connect their source-dependent scaling to a bipolar geometric reduction. The mobile invading-phase volume $V_I$ determines the net source rate; for $V_I(s)\propto s^\alpha$ in accumulated transport time $s$, the radial support grows with exponent $[1+\alpha(1-q)]/[2(2-q)]$. Continuing injection gives a source-fed profile distinct from the conserved-volume Barenblatt solution, while $\alpha=0$ recovers the classical profile. In the asymptotic large-plume bipolar equation, dimensional similarity gives exponent $[1+\alpha(1-q)]/(3-2q)$; its source-fed profile requires matching to the inner injector region. The theory is combined with time-dependent diffusivity $D_0(t)$ and image-derived measurements of nine Sleipner CO$_2$ layers. Previously obtained radius fits favor a simple exponential transport-relaxation law over more flexible alternatives, but remain quasi-self-similar fits rather than solutions of the new source-driven boundary-value problem. The analysis distinguishes the roles of mobile-volume history, nonlinear spreading, and geometry, and identifies the observations required to constrain them independently.

\end{abstract}

\maketitle 

\section{Introduction}
\label{sec:introduction}

Injection into porous media often produces finite, laterally spreading regions whose evolution is controlled by the competition between imposed pressure gradients, buoyancy, capillarity, phase mobility, and storage capacity. Geological CO$_2$ storage is a central example: after injection, the mobile CO$_2$ plume migrates beneath the caprock, spreads laterally, dissolves into resident brine, and leaves behind residually trapped gas \cite{HuppertNeufeld2014}. This process is also found to be central to climate mitigation~\cite{AlcaldeJohnsonRoberts2025CGS,change2014mitigation}. The plume footprint therefore provides a compact observable linking migration, trapping, dissolution, storage security, and the predictive assessment of future storage capacity. 

Closely related displacement problems arise when the injected phase is also used as a working fluid for heat recovery in coupled CO$_2$ storage--geothermal systems \cite{RandolphSaar2011}, and when gas injection is used to improve oil recovery, where sweep efficiency, breakthrough, gravity override, and viscous fingering are controlled by the same interplay between mobility contrast and porous-medium heterogeneity \cite{Homsy1987}. Similar moving-front dynamics also occur in porous electrodes, where transport limitations and electrochemical reactions generate depletion zones and nonuniform current distributions within a porous continuum \cite{ChenEtAl2022}.

Although these processes occur in different applications, porous-media models at Darcy scale share a common structure: conservation laws for flow and transport are coupled to constitutive and reaction terms, which represent mass produced or consumed by equilibrium and kinetic biogeochemical reactions \cite{SteefelEtAl2015}. For CO$_2$--brine systems, the mobile plume can be represented T a well-defined macroscopic interface even when capillary transition zones are retained \cite{GasdaEtAl2011}. At field scale, small-scale capillary heterogeneity can strongly alter plume migration \cite{JacksonKrevor2020}.

Classical Buckley--Leverett theory describes immiscible displacement through saturation-dependent fractional flow \cite{BuckleyLeverett1942}; conservative numerical methods resolve the resulting displacement fronts \cite{Tantardini2026MultiwaveletBL}. Recent extensions to multicomponent and fractured systems separate the pressure-driven total flux from buoyancy- and capillarity-related contributions to phase motion \cite{TantardiniAlonsoMarroquin2026GlobalBL}. The use of a global pressure also requires constitutive compatibility, as demonstrated for nonisothermal multiphase flow \cite{TantardiniAlonsoMarroquin2026GlobalPressure}. For buoyant CO$_2$ plumes confined beneath low-permeability layers, sharp-interface and gravity-current descriptions instead relate vertically integrated phase transport to the evolution of plume thickness and lateral extent \cite{NordbottenCelia2006Confined,HesseTchelepiCantwellOrr2007}. These approaches describe complementary physical regimes \cite{AlonsoMarroquinTantardini2026PRE}; a reduced nonlinear diffusion equation for layer thickness requires additional assumptions about vertical segregation and effective transport coefficients.

This motivates a reduced plume description based on geometric observables. The leading edge, centroid, equivalent radius, and thickness distribution provide compact measures of plume migration without resolving all local saturation gradients. In this reduced description, the plume support is the region where the reduced plume variable is present, and its edge is the free boundary used for scaling. Radial plume models provide this simplification when a single injection well dominates the geometry and the reservoir can be approximated as laterally homogeneous \cite{NordbottenCeliaBachu2005}. Polar coordinates describe plume spreading from a single injection pole, with the second pole formally located at infinity. Bipolar coordinates instead describe CO$_2$ migration between two finite poles within each reservoir layer: an effective entry point receiving CO$_2$ and an effective exit point through which CO$_2$ migrates into the overlying layer. These poles are geometric idealizations, since interlayer migration may occur through multiple entry and exit pathways distributed over finite regions. The bipolar representation reduces these distributed pathways to two effective locations, capturing the directional geometry of interlayer CO$_2$ migration.

Such geometric observables can be extracted directly from field monitoring data: time-lapse seismic surveys resolve plume footprints and
the thickness of individual CO$_2$ accumulations \cite{Arts2004}. A well-documented example is the Sleipner CO$_2$ storage site, where injection into the Utsira Sand began in 1996 and has been followed by a long sequence of time-lapse geophysical surveys \cite{Furre2017}. The seismic images show a vertically stacked plume composed of thin CO$_2$ accumulations beneath intra-reservoir mudstones \cite{Chadwick2004b}, with predominantly elliptical planforms \cite{Boait2012}, and a vertical seismic chimney above the injection region has been interpreted as a principal feeder to the upper layers \cite{Chadwick2004b}. The layer-wise evolution is consistent with buoyant lateral spreading modified by the mudstones and reservoir topography \cite{Boait2012}, and the uppermost accumulation largely determines the longer-term lateral footprint \cite{ChadwickNoy2010}. However, vertical transfer between the layers remains sensitive to the poorly constrained transmissibility of the mudstones \cite{ChadwickNoy2010}, and the layer-wise CO$_2$ distribution and dissolved fraction remain uncertain \cite{ringrose2026estimating}. This makes Sleipner a natural test case for a reduced description of the lateral spreading of individual layers.

Motivated by these conservation and gravity-current descriptions, we formulate a vertically averaged transport equation for plume thickness $h(\mathbf{x},t)$ and mobile invading-phase volume $V_I(t)$. The effective diffusivity $D(h,t)=D_0(t)h^{1-q}$ represents the combined thickness-gradient transport over the observed range of plume thickness; its power-law dependence is an explicit modeling assumption rather than an exact reduction of the complete multiphase equations. We derive the source-driven Hyper--Barenblatt similarity problem for a prescribed mobile-volume history, establish the corresponding radial spreading laws, and examine the effect of bipolar geometry on the asymptotic scaling of plumes with effective interlayer entry and exit locations.

The theoretical analysis is combined with image-derived areas, thicknesses, and volumes of the nine interpreted Sleipner layers. A time-dependent transport coefficient accommodates evolving plume-scale spreading capacity. Previously obtained radius fits based on a quasi-self-similar approximation are retained for comparison rather than presented as new Hyper--Barenblatt calculations. This distinction identifies which scaling results follow from the source-driven equations and which aspects of the field interpretation remain approximate.

Section~\ref{sec:model} introduces the vertically averaged balance, Hyper--Barenblatt similarity problem, bipolar limits, and time-dependent transport. Section~\ref{sec:results} describes the reconstruction of layer-resolved seismic measurements and their implications for plume spreading. Section~\ref{sec:conclusions} summarizes the analytical results, their relationship to the field observations, and the remaining validation requirements.

\section{Model}
\label{sec:model}

In this section we describe the reduced model for the fluid transport in porous media. We use the index \(I\) for the invading phase and the index \(D\) for the resident phase being displaced. Thus, in geological CO\(_2\) storage, \(I\) is the mobile CO\(_2\)-rich phase and \(D\) is the resident brine. In gas injection for oil recovery, \(I\) is the injected gas-rich phase and \(D\) is the oil-rich resident phase. The term ``invaded'' refers only to regions of the porous medium that have been occupied by the invading phase, not to the phase itself.

\subsection{Darcy-scale transport and vertically averaged plume equation}
\label{subsec:review_reduced_porous_medium_formulation}

The governing equations follow from two-phase mass conservation and Darcy's law. Phase velocities depend on pressure gradients, capillary pressure, buoyancy, and saturation-dependent mobility \cite{TantardiniAlonsoMarroquin2026GlobalBL}. We use a vertically averaged plume-thickness variable to represent lateral migration within each layer, with influx, upward transfer, and dissolution expressed through a net source term. The effective thickness-dependent transport coefficients introduced below require additional assumptions.

The phase densities are \(\rho_I\) and \(\rho_D\), and their saturations are \(S_I\) and \(S_D\), respectively. Mass conservation is imposed separately on the invading and
resident phases, accounting for fluid accumulation, Darcy
transport, external injection, and interphase mass transfer
due to CO$_2$ dissolution into the resident brine
\cite{SteefelEtAl2015}. The corresponding balance equations are

\begin{equation}
\phi\,\frac{\partial\bar{\rho}}{\partial t}+\nabla \cdot \mathbf{j}_m=\phi\,\Gamma_{\bar{\rho}}(\mathbf{x},t).
\label{eq:mixture_mass_compact_ID}
\end{equation}
Here \(\phi\) is porosity, while the mixture density \(\bar{\rho}\) and the density-weighted Darcy flux \(\mathbf{j}_m\) are
\begin{equation}
\bar{\rho}=\rho_I S_I+\rho_D S_D, \qquad \mathbf{j}_m=\rho_I\mathbf{v}_I+\rho_D\mathbf{v}_D .
\label{eq:mixture_density_flux_ID}
\end{equation}
The vectors \(\mathbf{v}_I\) and \(\mathbf{v}_D\) are the Darcy velocities of the invading and resident phases, respectively. The saturations satisfy \(S_I+S_D=1\), so the two phases fill the pore volume. The source term $\Gamma_{\bar\rho}$ is the net volumetric source--sink term in this balance, that is, the net rate of mass injection minus extraction per unit bulk volume.

Since the invading phase may be lighter or denser than the resident phase, we define the non-negative plume variable
\begin{equation}
\rho=\chi(\bar{\rho}-\rho_D)=|\rho_I-\rho_D|S_I, \qquad \chi=\operatorname{sgn}(\rho_I-\rho_D).
\label{eq:density_contrast_ID}
\end{equation}
For a lighter invading phase, as in CO\(_2\) or H\(_2\) displacing brine, \(\chi=-1\) and \(\rho=\rho_D-\bar{\rho}\). For a denser invading phase, \(\chi=1\) and \(\rho=\bar{\rho}-\rho_D\). Thus, in both cases, \(\rho=0\) corresponds to the resident phase alone, while increasing \(\rho\) measures increasing invading-phase content.

Because \(\rho_D\) is constant in the reduced model, Eq.~\eqref{eq:density_contrast_ID} gives \(\partial_t\rho=\chi\,\partial_t\bar{\rho}\). Multiplying Eq.~\eqref{eq:mixture_mass_compact_ID} by \(\chi\) gives the conservative balance for the plume variable,
\begin{equation}
\phi\frac{\partial \rho}{\partial t}+\nabla\cdot\mathbf{J}_\rho=\phi\,\Gamma_\rho(\mathbf{x},t), \qquad \mathbf{J}_\rho=\chi\mathbf{j}_m .
\label{eq:plume_mass_balance_source}
\end{equation}
The net source term in the mobile plume variable is written as
\begin{equation}
\Gamma_\rho\equiv\chi\Gamma_{\bar{\rho}}=\Gamma_{\mathrm{inj}}-\Gamma_{\mathrm{diss}} .
\label{eq:source_sink_decomposition}
\end{equation}
Here \(\Gamma_{\mathrm{inj}}\) represents volumetric injection of the invading phase, while \(\Gamma_{\mathrm{diss}}\) represents loss of mobile plume content by dissolution into the resident phase. Dissolution is therefore treated as a sink of the mobile plume variable.

In the reduced pressure description, we take the resident-phase pressure as the reference pressure. The capillary pressure is defined by
\[
p_c(S_I)=p_I-p_D,\qquad p\equiv p_D,\qquad p_I=p+p_c(S_I).
\]
Thus \(p\) is the resident-phase pressure, while the invading-phase pressure includes the capillary correction associated with curved fluid--fluid interfaces. Including gravity, Darcy's law for each phase is written as
\begin{equation}
\mathbf{v}_\alpha
=
-\,\frac{k\,k_{r\alpha}(S_\alpha)}{\mu_\alpha}
\left(\nabla p_\alpha-\rho_\alpha \mathbf{g}\right),
\qquad \alpha\in\{I,D\}.
\label{eq:darcy_phase_ID}
\end{equation}
where \(k\) is the intrinsic permeability, \(k_{r\alpha}\) is the relative permeability of phase \(\alpha\), \(\mu_\alpha\) is its dynamic viscosity, and \(\mathbf{g}\) is the gravitational acceleration vector. Since \(p_D=p\) and \(p_I=p+p_c\), substitution into Eq.~\eqref{eq:mixture_density_flux_ID} gives
\begin{equation}
\begin{aligned}
\mathbf{j}_m
&=
-k
\left[
\frac{k_{rI}(S_I)\rho_I}{\mu_I}
+
\frac{k_{rD}(S_D)\rho_D}{\mu_D}
\right]\nabla p \\
&\quad
-k
\frac{k_{rI}(S_I)\rho_I}{\mu_I}
\nabla p_c \\
&\quad
+k
\left[
\frac{k_{rI}(S_I)\rho_I^2}{\mu_I}
+
\frac{k_{rD}(S_D)\rho_D^2}{\mu_D}
\right]\mathbf{g}.
\end{aligned}
\label{eq:mixture_flux_pressure_capillary_gravity}
\end{equation}
Therefore, the plume-variable flux \(\mathbf{J}_\rho=\chi\mathbf{j}_m\) is
\begin{equation}
\begin{aligned}
\mathbf{J}_\rho
&=
-\chi k
\left[
\frac{k_{rI}(S_I)\rho_I}{\mu_I}
+
\frac{k_{rD}(S_D)\rho_D}{\mu_D}
\right]\nabla p \\
&\quad
-\chi k
\frac{k_{rI}(S_I)\rho_I}{\mu_I}
\nabla p_c \\
&\quad
+\chi k
\left[
\frac{k_{rI}(S_I)\rho_I^2}{\mu_I}
+
\frac{k_{rD}(S_D)\rho_D^2}{\mu_D}
\right]\mathbf{g}.
\end{aligned}
\label{eq:darcy_density_weighted_plume_flux}
\end{equation}
The three terms in Eq.~\eqref{eq:darcy_density_weighted_plume_flux} are the pressure-gradient contribution, the capillary-gradient contribution, and the gravitational body-force contribution.

The resident-phase pressure is related to the reduced density variable through an effective compressibility,
\begin{equation}
\kappa_{\mathrm{eff}}(\rho)
=
\frac{1}{\rho}
\left(\frac{\partial \rho}{\partial (\chi p)}\right)_{\mathrm{eff}} .
\label{eq:ceff_density_definition}
\end{equation}
This definition accounts for whether the invading phase is lighter or denser than the resident phase. Under isothermal conditions, Eq.~\eqref{eq:ceff_density_definition} gives
\begin{equation}
\chi\nabla p=\frac{1}{\rho \kappa_{\mathrm{eff}}(\rho)}\nabla \rho .
\label{eq:pressure_gradient_ID}
\end{equation}
The capillary pressure is also represented at the reduced scale as an effective function of the plume variable, so that
\begin{equation}
\nabla p_c
=
\left(\frac{\partial p_c}{\partial \rho}\right)_{\mathrm{eff}}\nabla\rho .
\label{eq:capillary_gradient_reduced}
\end{equation}
Here $(\partial p_c/\partial\rho)_{\mathrm{eff}}$ is an effective coefficient that closes the capillary term in the reduced model; it lumps the effects of drainage, imbibition, and residual trapping into a single plume-scale closure.

Using Eqs.~\eqref{eq:pressure_gradient_ID} and~\eqref{eq:capillary_gradient_reduced}, the pressure--capillary part of Eq.~\eqref{eq:darcy_density_weighted_plume_flux} that is driven by the pressure and capillary-pressure gradients, denoted by the superscript $(p+c)$, is written as
\begin{equation}
\mathbf{J}^{(p+c)}_\rho=-\phi D^0_p\nabla\rho .
\label{eq:pressure_capillary_flux_reduced}
\end{equation}
The effective pressure--capillary diffusivity is
\begin{equation}
\begin{aligned}
D^0_p
&=
\frac{k}{\phi}
\left\{
\frac{1}{\rho\kappa_{\mathrm{eff}}(\rho)}
\left[
\frac{k_{rI}(S_I)\rho_I}{\mu_I}
+
\frac{k_{rD}(S_D)\rho_D}{\mu_D}
\right]
\right.\\
&\qquad\left.
+
\chi
\frac{k_{rI}(S_I)\rho_I}{\mu_I}
\left(\frac{\partial p_c}{\partial \rho}\right)_{\mathrm{eff}}
\right\}.
\end{aligned}
\label{eq:pressure_diffusivity_general}
\end{equation}
 The reduced model is applied over plume ranges where the effective coefficient \(D^0_p\) remains positive.

The gravity part of Eq.~\eqref{eq:darcy_density_weighted_plume_flux} is reduced through the gravity-current approximation appropriate for a vertically segregated plume. We let \(h(\mathbf{x},t)\) be the local thickness of the region occupied by the invading phase under a horizontal confining layer of thickness \(H\), where \(\mathbf{x}\equiv(x,y)\) is the two-dimensional horizontal coordinate. The three-dimensional plume is then represented by an effective two-dimensional field, with \(h\) carrying the vertically integrated phase content. Inside the region occupied by the invading phase, the resident phase remains present at residual saturation \(S_{D,\mathrm{res}}\).

The vertically averaged invading-phase saturation in Eq.~\eqref{eq:density_contrast_ID} is therefore
\begin{equation}
S_I\simeq (1-S_{D,\mathrm{res}})\frac{h}{H},
\qquad
\rho\simeq |\rho_I-\rho_D|(1-S_{D,\mathrm{res}})\frac{h}{H}.
\label{eq:rho_height_relation}
\end{equation}
Thus the plume variable \(\rho\) is proportional to the plume thickness \(h\). This change of variable transfers the reduced transport equation from the density-contrast variable to the thickness variable; the constant of proportionality is included in the effective transport coefficients.

The hydrostatic pressure variation associated with a laterally varying plume thickness produces a gravity-current pressure gradient proportional to
\[
|\rho_D-\rho_I|g\nabla h .
\]
The density entering this hydrostatic estimate is the fluid density contrast \(|\rho_D-\rho_I|\), while \(\rho\) in Eq.~\eqref{eq:rho_height_relation} is the reduced plume variable. Using a representative invading-phase relative permeability \(k_{rI}^{\ast}\), Darcy's law gives the vertically averaged gravity-current flux scale
\begin{equation}
\mathbf{J}^{(g)}_{h}
\simeq
-\frac{k k_{rI}^{\ast}}{\mu_I}
|\rho_D-\rho_I|g(1-S_{D,\mathrm{res}})\,h\nabla h .
\label{eq:gravity_current_flux_scale}
\end{equation}
The factor \(h\) appears because the horizontal Darcy velocity is integrated over the thickness of the mobile invading layer. Writing this result in the reduced form
\begin{equation}
\mathbf{J}^{(g)}_{h}=-\phi D_g h\nabla h,
\label{eq:height_gravity_current_flux}
\end{equation}
defines the effective gravity-current coefficient \(D_g\). This coefficient collects permeability, invading-phase mobility, density contrast, residual resident-phase saturation, vertical averaging, and the representative relative permeability. It may depend on time through changes in mobility or saturation structure and is treated as an effective coefficient in the reduced model.

The pressure--capillary contribution is written in the same thickness variable as
\begin{equation}
\mathbf{J}^{(p+c)}_{h}=-\phi D_p\nabla h,
\label{eq:height_pressure_capillary_flux}
\end{equation}
where \(D_p\) is the effective pressure--capillary coefficient in the thickness equation. It inherits the dependence of \(D^0_p\) on effective compressibility, capillary pressure, relative permeability, phase density, viscosity, and saturation structure, together with the constant conversion between \(\rho\) and \(h\).

Defining the thickness source term by converting the plume-variable source in Eq.~\eqref{eq:plume_mass_balance_source} to an equivalent thickness source, the reduced balance becomes
\begin{equation}
\phi\frac{\partial h}{\partial t}+\nabla\cdot\mathbf{J}_h=\phi\Gamma_h(\mathbf{x},t),
\label{eq:height_mass_balance_source}
\end{equation}
where \(\Gamma_h\) represents volumetric injection minus dissolution, expressed in the equivalent thickness variable, and the reduced thickness flux is
\begin{equation}
\mathbf{J}_h=\mathbf{J}^{(p+c)}_{h}+\mathbf{J}^{(g)}_{h}
=-\phi\left(D_p+D_g h\right)\nabla h .
\label{eq:closed_height_flux_pressure_gravity}
\end{equation}
Substituting Eq.~\eqref{eq:closed_height_flux_pressure_gravity} into Eq.~\eqref{eq:height_mass_balance_source} gives the general reduced thickness equation
\begin{equation}
\frac{\partial h}{\partial t}=\nabla\cdot\left[\left(D_p+D_g h\right)\nabla h\right]+\Gamma_h(\mathbf{x},t).
\label{eq:general_height_equation_pressure_gravity_source}
\end{equation}
Equation~\eqref{eq:general_height_equation_pressure_gravity_source} retains pressure--capillary spreading, vertically averaged gravity-current spreading, volumetric injection, and dissolution in a single nonlinear transport equation for the plume thickness \(h(\mathbf{x},t)\). The pressure--capillary coefficient \(D_p\) remains general in this subsection; its effective power-law form is introduced below when the nonlinear diffusivity reduction is defined.

Thus, the purpose of this subsection is not to introduce a separate reduced theory, but to translate the previously developed nonhomogeneous porous-medium formulation into the variables used in the present Sleipner analysis. The new developments in this paper begin in the following subsections, where the reduced equation is specialized to bipolar large-plume geometry and to a time-dependent transport prefactor \(D_0(t)\).

\subsection{Effective nonlinear diffusivity and power-law reduction}
\label{subsec:effective_diffusivity_barenblatt}

The reduced thickness equation~\eqref{eq:general_height_equation_pressure_gravity_source}
depends on the total effective diffusivity,
\begin{equation}
D(t,h)=D_p(t,h)+D_g(t)h .
\label{eq:total_effective_diffusivity}
\end{equation}
The pressure-driven contribution \(D_p\) is controlled by the effective compressibility of the reduced plume variable and by the mobility of the two phases. Using the thickness--density relation in Eq.~\eqref{eq:rho_height_relation}, and treating \(S_{D,\mathrm{res}}\) and \(H\) as constants, the definition in Eq.~\eqref{eq:ceff_density_definition} gives
\[
\kappa_{\mathrm{eff}}=\frac{1}{h}\frac{\partial h}{\partial p}
+\chi\frac{\rho_I(p)}{|\rho_I(p)-\rho_D|}\kappa_I(p),
\qquad
\kappa_I(p)=\frac{1}{\rho_I(p)}\frac{\partial \rho_I}{\partial p}.
\]
The first term is a saturation--thickness compressibility: it measures the relative increase of plume thickness per unit pressure. The second term is the density compressibility of the invading phase. For a lighter invading phase, such as CO\(_2\) in brine, \(\chi=-1\), so increasing gas density reduces the density contrast \(|\rho_I-\rho_D|\); this contribution therefore enters with the opposite sign.

After rewriting the density-contrast equation in terms of the plume thickness \(h\), the pressure-driven diffusivity becomes
\begin{equation}
D_p=\frac{k}{\phi h\kappa_{\mathrm{eff}}(h,p)}
\left[
\frac{k_{rI}(S_I(h))\rho_I(p)}{\mu_I(p)}
+
\frac{k_{rD}(S_D(h))\rho_D}{\mu_D(p)}
\right].
\label{eq:pressure_diffusivity_height_general}
\end{equation}
Constant factors associated with the conversion from \(\rho\) to \(h\) are absorbed into \(D_p\).

The full coefficient \(D(t,h)\) contains pressure-driven spreading, vertically averaged gravity-current spreading, saturation-dependent mobility, capillary effects, compressibility, and time-dependent changes in the effective transport state. To obtain a reduced porous-media form, we approximate this coefficient over the observed plume-thickness range by a local power law. Equivalently, we assume that the logarithmic slope of the total diffusivity is approximately constant over the range of \(h\) being modeled:
\begin{equation}
\frac{\partial\log D(t,h)}{\partial\log h}\simeq 1-q .
\label{eq:effective_exponent_log_slope}
\end{equation}
This gives the effective nonlinear diffusivity
\begin{equation}
D(t,h)\simeq D_0(t)h^{1-q}.
\label{eq:effective_power_law_diffusivity}
\end{equation}
Here \(q\) is an effective exponent describing the net thickness dependence of the reduced transport coefficient. It is not the gas-compressibility exponent alone; it summarizes the combined thickness dependence of pressure diffusion, gravity-current spreading, relative permeability, capillarity, and saturation structure over the modeled plume-thickness range.

Substituting Eq.~\eqref{eq:effective_power_law_diffusivity} into Eq.~\eqref{eq:general_height_equation_pressure_gravity_source} gives the non-homogeneous effective porous-media equation
\begin{equation}
\frac{\partial h}{\partial t}
=
\nabla\cdot\left[D_0(t)h^{1-q}\nabla h\right]
+
\Gamma_h(\mathbf{x},t).
\label{eq:effective_pme_source_height}
\end{equation}

Introducing the stretched time
\begin{equation}
s(t)=\int_0^t D_0(t')\,dt'
\label{eq:stretched_time_D0}
\end{equation}
transforms Eq.~\eqref{eq:effective_pme_source_height} into
\begin{equation}
\frac{\partial h}{\partial s}
=
\nabla\cdot\left(h^{1-q}\nabla h\right)
+
\widetilde{\Gamma}_h(\mathbf{x},s),
\label{eq:effective_pme_stretched_time_source}
\end{equation}
where
\begin{equation}
\widetilde{\Gamma}_h(\mathbf{x},s)
=
\frac{\Gamma_h(\mathbf{x},t(s))}{D_0(t(s))}.
\label{eq:stretched_source_term}
\end{equation}
Equation~\eqref{eq:effective_pme_stretched_time_source} is the non-homogeneous porous-media equation in stretched time.

\subsection{Prescribed sources and Hyper--Barenblatt similarity}
\label{sec:hyper_barenblatt}

The thickness equation, Eq.~\eqref{eq:effective_pme_stretched_time_source},
is supplemented by a prescribed source history expressed in terms
of the mobile invading-phase volume $V_I$. With the effective mobile pore-volume fraction
\begin{equation}
\phi_I=\phi(1-S_{D,\mathrm{res}}),
\label{eq:phi_I_definition}
\end{equation}
its axisymmetric definition is
\begin{equation}
V_I(t)=2\pi\phi_I\int_0^{R(t)}h(r,t)r\,dr.
\label{eq:VI_from_h_bipolar}
\end{equation}
Here $V_I$ is a mobile-fluid volume, not the volume of all injected CO$_2$, and $R$ denotes the compact support of the idealized thickness field. The independently specified net rate, including addition to or removal from the mobile phase, is
\begin{equation}
\frac{dV_I}{dt}=Q_{I,\mathrm{in}}(t)-Q_{I,\mathrm{out}}(t)-Q_{I,\mathrm{loss}}(t).
\label{eq:hyper_net_volume_rate}
\end{equation}
Fo    r a localized source at the origin, the idealized source in stretched time is $\widetilde\Gamma_h(\mathbf x,s)=\phi_I^{-1}(dV_I/ds)\,\delta^{(2)}(\mathbf x)$, with $dV_I/ds=(dV_I/dt)/D_0(t)$. Away from the source, Eq.~\eqref{eq:effective_pme_stretched_time_source} is homogeneous, but its origin must satisfy the integrated-flux condition
\begin{equation}
-2\pi\phi_I\lim_{r\to0^+}r h^{1-q}\frac{\partial h}{\partial r}=\frac{dV_I}{ds}.
\label{eq:hyper_radial_source_flux}
\end{equation}
This condition, rather than substitution of a variable $V_I(t)$ into a conserved-volume profile, determines the source-fed solution. A nonzero finite well radius replaces the ideal singular point-source limit by a specified well-boundary flux.

Write $n=1-q>0$ and seek a compact radial similarity profile for the source history $V_I(s)=V_\star(s/s_\star)^\alpha$ with $\alpha\ge0$:
\begin{equation}
h(r,s)=H_\star\left(\frac{s}{s_\star}\right)^{a_\alpha}F_\alpha(\eta),\quad
\eta=\frac{r}{R_\star(s/s_\star)^{\beta_\alpha}}.
\label{eq:hyper_similarity_ansatz}
\end{equation}
The fixed scales are chosen so that $H_\star^n s_\star/R_\star^2=1$, and the compact front is at $\eta=1$. The volume constraint gives $V_\star=2\pi\phi_I H_\star R_\star^2 I_\alpha$, where
\begin{equation}
I_\alpha=\int_0^1F_\alpha(\eta)\eta\,d\eta.
\label{eq:hyper_volume_integral}
\end{equation}
Matching the time exponents in the nonlinear diffusion equation and in the volume integral yields
\begin{equation}
\beta_\alpha=\frac{1+\alpha(1-q)}{2(2-q)},\qquad
a_\alpha=\frac{\alpha-1}{2-q}.
\label{eq:hyper_radial_exponents}
\end{equation}
These exponents give the radial spreading law $R\propto s^{\beta_\alpha}$. In particular, $\alpha=0$ produces $R\propto s^{1/[2(2-q)]}$, whereas $\alpha=1$ gives $R\propto s^{1/2}$ independently of $q$. The latter statement describes constant mobile-volume addition per unit $s$, not necessarily constant injection per unit physical time when $D_0(t)$ varies.

Substitution of Eq.~\eqref{eq:hyper_similarity_ansatz} into the radial equation gives the nonlinear boundary-value problem
\begin{equation}
a_\alpha F_\alpha-\beta_\alpha\eta F_\alpha'=\frac{1}{\eta}\frac{d}{d\eta}\!\left(\eta F_\alpha^{1-q}F_\alpha'\right),\quad 0<\eta<1.
\label{eq:hyper_profile_ode}
\end{equation}
Its compact-front conditions and prescribed origin flux are
\begin{equation}
F_\alpha(1)=0,\qquad \lim_{\eta\to1^-}\eta F_\alpha^{1-q}F_\alpha'=0,
\label{eq:hyper_front_conditions}
\end{equation}
\begin{equation}
-\lim_{\eta\to0^+}\eta F_\alpha^{1-q}F_\alpha'=\alpha I_\alpha.
\label{eq:hyper_dimensionless_source_flux}
\end{equation}
The source term fixes the shape through Eq.~\eqref{eq:hyper_dimensionless_source_flux}. For $\alpha=0$ the regular Barenblatt profile is recovered:
\begin{equation}
F_0(\eta)=\left[\frac{1-q}{4(2-q)}(1-\eta^2)\right]_+^{1/(1-q)}.
\label{eq:hyper_classical_profile}
\end{equation}
For $\alpha>0$, continuing localized injection instead produces the integrable near-source behavior
\begin{equation}
F_\alpha^{2-q}(\eta)\sim(2-q)\alpha I_\alpha\ln\!\left(\frac1\eta\right),\qquad \eta\to0^+.
\label{eq:hyper_origin_log}
\end{equation}
We call the solutions of Eqs.~\eqref{eq:hyper_profile_ode}--\eqref{eq:hyper_dimensionless_source_flux} Hyper--Barenblatt profiles, to distinguish the prescribed-source family from the conserved-volume solution \cite{AlonsoMarroquinTantardini2026PRE}. The injected profile is not a polynomial in $1-\eta^2$ and cannot be obtained by changing only the amplitude of Eq.~\eqref{eq:hyper_classical_profile}. The ideal point-source singularity also requires a finite-well or bounded-thickness treatment whenever $h$ approaches the confining layer thickness. Figure~\ref{fig:hyper_source_profiles} compares source-compatible radial profiles with the regular Barenblatt limit.

{\color{red}
\begin{figure}[t]
\centering
\includegraphics[width=\linewidth]{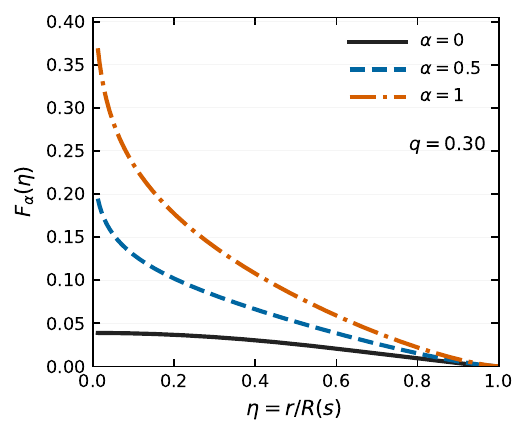}
\caption{Dimensionless radial Hyper--Barenblatt similarity profiles for $q=0.30$ and $\alpha=0$, $0.5$, and $1$, in the common unit-diffusivity normalization. The $\alpha=0$ curve corresponds to the regular Barenblatt solution with conserved volume, whereas the source-driven profiles ($\alpha>0$) satisfy the origin-flux condition of Eq.~\eqref{eq:hyper_dimensionless_source_flux}. The curves are displayed for $\eta\geq0.012$ because the ideal source-fed solutions exhibit a weak logarithmic divergence at the origin. All profiles have compact support, with the front normalized to $\eta=1$.}
\label{fig:hyper_source_profiles}
\end{figure}
}

For a power-law source in $s$, dimensional normalization gives the radial relation
\begin{equation}
R(s)=C_{s,\alpha,q}\left[\left(\frac{V_I(s)}{\phi_I}\right)^{1-q}s\right]^{1/[2(2-q)]},
\label{eq:hyper_radial_volume_law}
\end{equation}
where $C_{s,\alpha,q}$ is fixed by the dimensionless boundary-value problem and depends on the source exponent $\alpha$. This is a similarity law for power-law $V_I(s)$, not an exact instantaneous-volume formula for arbitrary injection or inter-layer transfer histories. After shut-in, $V_I$ remains constant only if extraction, dissolution, and immobilization can be neglected; the computed shut-in thickness field remains the initial condition for subsequent redistribution, and the $\alpha=0$ profile is its asymptotic reference rather than an instantaneous replacement.

\subsection{Bipolar plume geometry}
\label{subsec:bipolar_plume_geometries}

Bipolar coordinates reduce the two-dimensional thickness equation to a radial-like equation adapted to two geometric poles. For a physical injector--extractor pair these poles can coincide with the wells, but for the Sleipner storage site the second pole is a geometric reference and must not be described as an actual CO$_2$ extraction well. The stretched time remains $s(t)$ from Eq.~\eqref{eq:stretched_time_D0}. The reduction assumes thickness constant on each bipolar circle; Appendix~\ref{APP:Bipolar} gives the metric calculation.

Let $L$ be the separation between the two geometric poles and define $c=L/2$. For an actual well pair, $L$ may be fixed by the well locations; in the Sleipner application it is not an independently established injector--extractor separation. The bipolar transformation is
\begin{equation}
x=\frac{c\sinh\tau}{\cosh\tau-\cos\sigma}, \qquad y=\frac{c\sin\sigma}{\cosh\tau-\cos\sigma}.
\label{eq:bipolar_map}
\end{equation}
The two poles are located at \(\tau\to\pm\infty\), corresponding to the two foci \(x=\pm c\). Since \(h\) denotes plume thickness, the bipolar metric factor is denoted by \(\mathcal H\):
\begin{equation}
\mathcal H(\tau,\sigma)=\frac{c}{\cosh\tau-\cos\sigma},
\label{eq:bipolar_scale_factor}
\end{equation}
and the area element is \(dA=\mathcal H^2\,d\tau\,d\sigma\).

The shell-averaged reduction starts from the assumption \(h=h(\tau,s)\). Since the thickness is constant along each curve \(\tau=\mathrm{const.}\), the tangential derivative with respect to \(\sigma\) vanishes. Multiplying the stretched-time equation by the area factor \(\mathcal H^2\) and integrating over \(0\le\sigma<2\pi\) gives
\begin{equation}
\frac{\partial h}{\partial s}
=
\frac{1}{G(\tau)}
\frac{\partial}{\partial\tau}
\left(
h^{1-q}\frac{\partial h}{\partial\tau}
\right)
+
\widetilde{\Gamma}_h^{B}(\tau,s),
\label{eq:bipolar_tau_reduced_pme_h}
\end{equation}
where
\begin{equation}
G(\tau)=\frac{1}{2\pi}\int_0^{2\pi}\mathcal H^2\,d\sigma
=
\frac{c^2\cosh\tau}{(-\sinh\tau)^3},
\qquad \tau<0,
\label{eq:G_tau_bipolar}
\end{equation}
and
\begin{equation}
\widetilde{\Gamma}_h^{B}(\tau,s)
=
\frac{1}{2\pi G(\tau)}
\int_0^{2\pi}
\widetilde{\Gamma}_h(\tau,\sigma,s)\mathcal H^2\,d\sigma .
\label{eq:bipolar_shell_source}
\end{equation}
The source term \(\widetilde{\Gamma}_h^{B}\) is therefore the shell-averaged source--sink contribution in stretched time.

For the injection branch \(\tau<0\), the bipolar circles enclose the pole at \(x=-c\). It is useful to replace \(\tau\) by the circle radius
\begin{equation}
r=-\frac{c}{\sinh\tau}.
\label{eq:bipolar_radius_tau}
\end{equation}
The center of the corresponding circle is
\begin{equation}
x_c(r)=-\sqrt{c^2+r^2}.
\label{eq:xc_r_relation}
\end{equation}
Using this change of variable, Eq.~\eqref{eq:bipolar_tau_reduced_pme_h} becomes
\begin{equation}
\frac{\partial h}{\partial s}
=
\frac{1}{r}\frac{\partial}{\partial r}
\left[
r\mathcal B(r)h^{1-q}\frac{\partial h}{\partial r}
\right]
+
\widehat{\Gamma}_h^{B}(r,s),
\label{eq:bipolar_r_pme_h_source}
\end{equation}
where
\begin{equation}
\mathcal B(r)=\sqrt{1+\frac{r^2}{c^2}} .
\label{eq:B}
\end{equation}

The factor \(\mathcal B(r)\) is the bipolar geometric correction. It reflects how the centers of the bipolar coordinate circles shift relative to the selected reference pole as the plume expands; a physical extraction well is not required for this coordinate transformation. For \(r\ll c\), \(\mathcal B(r)\simeq1\), and Eq.~\eqref{eq:bipolar_r_pme_h_source} approaches the ordinary radial porous-media equation with source. For \(r\gg c\), \(\mathcal B(r)\simeq r/c\), and the source--sink geometry changes the spreading law.

The mobile volume $V_I$ and its source balance are defined by Eqs.~\eqref{eq:VI_from_h_bipolar} and \eqref{eq:hyper_net_volume_rate}. The bipolar change of variables preserves the physical area element $2\pi r\,dr$ in the shell-integrated balance. Consequently, a source feeding the shell-averaged equation must supply the prescribed $dV_I/ds$, whether it is represented by a localized pole flux or by a distributed source $\widehat\Gamma_h^{B}$. The radius-volume relation therefore depends on both the geometry and the source history. We reserve the term \emph{Hyper--Barenblatt similarity} for an actual power-law source with its required flux condition; the instantaneous-volume radius formula used for empirical fitting is explicitly a quasi-self-similar approximation when the observed layer volume is not a power law.

\subsubsection{Small-plume limit}
\label{sec:small_hyper_limit}

For $r\ll c$, $\mathcal B(r)\simeq1$ and Eq.~\eqref{eq:bipolar_r_pme_h_source} becomes the axisymmetric nonlinear porous-medium equation,
\begin{equation}
\frac{\partial h}{\partial s}=\frac1r\frac{\partial}{\partial r}\!\left(rh^{1-q}\frac{\partial h}{\partial r}\right)+\widetilde\Gamma_h^B(r,s).
\label{eq:pme_stretched_time_bipolar_small_source}
\end{equation}
When the net source is localized at the injection pole, it is prescribed through Eq.~\eqref{eq:hyper_radial_source_flux}; its solution is the Hyper--Barenblatt profile of Eqs.~\eqref{eq:hyper_similarity_ansatz}--\eqref{eq:hyper_dimensionless_source_flux}. In terms of $V_I$ the normalized thickness is
\begin{equation}
h(r,s)=\frac{V_I(s)}{2\pi\phi_I R(s)^2I_\alpha}F_\alpha\!\left(\frac{r}{R(s)}\right).
\label{eq:hyper_radial_height_profile}
\end{equation}
For a conserved mobile volume, $\alpha=0$, the source vanishes and Eq.~\eqref{eq:hyper_radial_height_profile} reduces to the classical finite-support Barenblatt profile,
\begin{equation}
h(r,s)=\frac{(2-q)V_I}{\pi\phi_I(1-q)R(s)^2}\left[1-\left(\frac{r}{R(s)}\right)^2\right]_+^{1/(1-q)}.
\label{eq:bipolar_small_plume_height_profile}
\end{equation}
This polynomial profile must not be used as the exact solution during localized continuous injection. Its source-driven counterpart instead has the near-source behavior in Eq.~\eqref{eq:hyper_origin_log}.

The radius law for $V_I(s)\propto s^\alpha$ is
\begin{equation}
R(s)=B_{s,\alpha}\,V_I(s)^{\frac{1-q}{2(2-q)}}s^{\frac{1}{2(2-q)}},
\label{eq:bipolar_small_plume_radius_VI}
\end{equation}
where $B_{s,\alpha}$ absorbs $\phi_I$ and the profile normalization and depends on $\alpha$ as well as $q$. It follows from solving the similarity problem with the prescribed source flux, not from imposing a constant-volume profile with a variable amplitude. A constant-volume plume follows
\begin{equation}
R(s)\propto s^{1/[2(2-q)]},
\label{eq:small_plume_shutin_scaling}
\end{equation}
whereas a constant net addition rate in stretched time ($\alpha=1$) gives
\begin{equation}
R(s)\propto s^{1/2}.
\label{eq:small_plume_constant_injection_scaling_general}
\end{equation}
For constant $D_0$ and constant physical injection rate $Q_I=dV_I/dt$, $s\propto t$, so
\begin{equation}
R(t)\propto t^{1/2}.
\label{eq:small_plume_constant_injection_scaling}
\end{equation}
If $D_0(t)$ evolves, constant $Q_I$ does not produce $V_I\propto s$ and Eq.~\eqref{eq:small_plume_constant_injection_scaling_general} is not an exact similarity law in physical time. The same qualification applies if net volume addition is modified by dissolution or transfer between layers.

\subsubsection{Large-plume limit}
\label{sec:large_hyper_limit}

For $r\gg c$, $\mathcal B(r)\simeq r/c$ and the shell-averaged equation becomes
\begin{equation}
\frac{\partial h}{\partial s}=\frac1r\frac{\partial}{\partial r}\!\left(\frac{r^2}{c}h^{1-q}\frac{\partial h}{\partial r}\right)+\widehat\Gamma_h^B(r,s).
\label{eq:pme_stretched_time_bipolar_large_source}
\end{equation}
The factor $r/c$ alters the nonlinear flux and therefore changes the source-dependent similarity exponent. For a power-law mobile volume $V_I(s)\propto s^\alpha$, suppose the outer region admits $h\propto s^{a_{\alpha}^{\ell}}F_{\alpha}^{\ell}(r/s^{\beta_{\alpha}^{\ell}})$ with finite integrated volume. Balancing the time derivative, nonlinear flux, and volume gives
\begin{equation}
\beta_{\alpha}^{\ell}=\frac{1+\alpha(1-q)}{3-2q},\qquad a_{\alpha}^{\ell}=\alpha-2\beta_{\alpha}^{\ell}.
\label{eq:large_plume_hyper_exponents}
\end{equation}
The exponents of the radius-volume representation are thus
\begin{equation}
\alpha_q=\frac{1-q}{3-2q},\qquad\gamma_q=\frac{1}{3-2q}.
\label{eq:large_plume_barenblatt_exponents}
\end{equation}
In analogy with the radial case, the source-compatible similarity coefficient is different for different $\alpha$:
\begin{equation}
R(s)=B_{l,\alpha}\,V_I(s)^{\alpha_q}s^{\gamma_q},\qquad V_I(s)\propto s^\alpha.
\label{eq:bipolar_large_plume_radius_VI}
\end{equation}
The coefficient $B_{l,\alpha}$ depends on $q$, $\alpha$, $\phi_I$, and the geometric length $c$. It is not fixed solely by conserving the volume of the classical Barenblatt profile. In dimensionless variables, the outer profile obeys
\begin{equation}
a_{\alpha}^{\ell}F_{\alpha}^{\ell}-\beta_{\alpha}^{\ell}\eta(F_{\alpha}^{\ell})'=\frac1\eta\frac{d}{d\eta}\!\left[\eta^2(F_{\alpha}^{\ell})^{1-q}(F_{\alpha}^{\ell})'\right].
\label{eq:hyper_bipolar_profile_ode}
\end{equation}
Because Eq.~\eqref{eq:pme_stretched_time_bipolar_large_source} holds only for $r\gg c$, the source-fed profile cannot be determined by extending this outer equation uncritically to $r=0$. Its flux normalization must be matched to an inner region governed by the full factor $\mathcal B(r)$. Equation~\eqref{eq:large_plume_hyper_exponents} is therefore an asymptotic scaling result; the complete source-driven bipolar profile and its amplitude require inner--outer matching or solution of Eq.~\eqref{eq:bipolar_r_pme_h_source} with a prescribed flux.

In the conserved-volume case $\alpha=0$, the regular outer solution is
\begin{equation}
h(r,s)=\frac{(2-q)(3-2q)V_I}{2\pi\phi_I(1-q)^2R(s)^2}\left[1-\frac{r}{R(s)}\right]_+^{1/(1-q)}.
\label{eq:bipolar_large_plume_height_profile}
\end{equation}
The corresponding asymptotic laws are
\begin{equation}
R(s)\propto s^{1/(3-2q)}\quad(\alpha=0),
\label{eq:large_plume_shutin_scaling}
\end{equation}
\begin{equation}
R(s)\propto s^{(2-q)/(3-2q)}\quad(\alpha=1).
\label{eq:large_plume_constant_injection_scaling_general}
\end{equation}
For constant $D_0$ and constant physical volume-addition rate, the latter becomes
\begin{equation}
R(t)\propto t^{(2-q)/(3-2q)}.
\label{eq:large_plume_constant_injection_scaling}
\end{equation}
These source-dependent exponents distinguish the radial and large-bipolar limits, but do not establish that the Sleipner data satisfy the assumptions of a large-plume injector--extractor geometry.

\begin{table}[t]
\caption{Similarity exponents $\beta$ for the radius law $R\propto s^\beta$. Constant physical injection corresponds to $\alpha=1$ only when $D_0$ is constant.}
\label{tab:hyper_scaling_exponents}
\begin{ruledtabular}
\begin{tabular}{lcc}
Geometry & $\alpha=0$ & $\alpha=1$ \\
Radial ($R\ll c$) & $1/[2(2-q)]$ & $1/2$ \\
Large bipolar ($R\gg c$) & $1/(3-2q)$ & $(2-q)/(3-2q)$
\end{tabular}
\end{ruledtabular}
\end{table}

\subsection{Time-dependent transport coefficient: impairment, aging, and enhancement}
\label{subsec:time_dependent_transport_coefficient}

Although the reduced PME has a compact form, much of the unresolved material evolution is carried by the prefactor \(D_0(t)\). After the effective power-law reduction of the nonlinear diffusivity, the exponent \(q\) controls the dependence on plume thickness, whereas \(D_0(t)\) controls the time-dependent magnitude of the transport. Changes in permeability, porosity, relative permeability, viscosity contrast, effective compressibility, phase density, capillarity, and saturation structure therefore enter the reduced model through the temporal evolution of \(D_0(t)\). Depending on the dominant process, this evolution may represent impairment, aging, or enhancement of plume spreading.

To describe this evolution, we use a \(q_a\)-exponential activation law,
\begin{equation}
D_0(t)=D_0(\infty)+\left[D_0(0)-D_0(\infty)\right]e_{q_a}\!\left(-\frac{t}{t_a}\right),
\label{eq:D0_q_exponential_activation}
\end{equation}
where \(D_0(0)\) is the initial transport prefactor, \(D_0(\infty)\) is its long-time value, \(t_a\) is the activation time, and \(q_a\) controls the relaxation shape. The \(q_a\)-exponential is defined by
\begin{equation}
e_{q_a}(z)=\left[1+(1-q_a)z\right]_+^{1/(1-q_a)} .
\label{eq:q_exponential_definition}
\end{equation}
This form includes exponential relaxation as the limit \(q_a\to1\), algebraic relaxation for \(q_a>1\), and inverse-time relaxation for \(q_a=2\). These cases provide a compact representation of different plume-scale responses: rapid approach to a limiting transport state, gradual aging or impairment, and persistent slow evolution over the observation window. Physical examples include salt precipitation, drying, fines migration, wettability alteration, stress-sensitive permeability, mineral reaction, and chemically modified displacement; the corresponding mechanisms are summarized in Appendix~\ref{APP:TimeDependence}.

The radius laws depend on \(D_0(t)\) only through the accumulated spreading time \(s(t)\) defined in Eq.~\eqref{eq:stretched_time_D0}. Combining Eq.~\eqref{eq:D0_q_exponential_activation} with Eq.~\eqref{eq:stretched_time_D0} gives
\begin{equation}
s(t)=D_0(\infty)t+\left[D_0(0)-D_0(\infty)\right]I_{q_a}(t),
\label{eq:stretched_time_q_exponential_closed}
\end{equation}
where
\begin{equation}
    I_{q_a}(t)=
\begin{cases}
t_a\left[1-\exp\left(-\dfrac{t}{t_a}\right)\right],
& q_a\rightarrow 1,\\[10pt]
\dfrac{t_a}{q_a-2}
\left[
\left(1+(q_a-1)\dfrac{t}{t_a}\right)^{\frac{q_a-2}{q_a-1}}
-1
\right],
& q_a>1,\;\\ 
&q_a\neq2,\\[12pt]
t_a\log\left(1+\dfrac{t}{t_a}\right),
& q_a=2.\label{Eq.integralevaluation}
\end{cases}
\end{equation}

The exact source-driven similarity laws require that $V_I$ be a power law in the accumulated time $s$, not merely in physical time. Where a differentiable source history is available, its instantaneous logarithmic slope in stretched time is
\begin{equation}
\alpha_{\mathrm{eff}}(t)=\frac{d\log V_I}{d\log s}=\frac{s(t)}{V_I(t)D_0(t)}\frac{dV_I}{dt}.
\label{eq:hyper_alpha_effective}
\end{equation}
Only when $\alpha_{\mathrm{eff}}$ remains approximately constant over the relevant interval can a fixed $\alpha$ describe the measured evolution. If $\alpha_{\mathrm{eff}}$ varies strongly, or if a layer loses mobile volume, the fitted instantaneous-volume radius formula remains approximate and a source-driven numerical evolution is required. Following actual shut-in at $t_s$, the subsequent evolution uses the inherited thickness field and the accumulated post-shut-in time $s(t)-s(t_s)$; it does not reset the thickness to a Barenblatt shape.

Thus the logarithmic term appears in the accumulated spreading time for \(q_a=2\), while the corresponding transient part of \(D_0(t)\) decays as an inverse-time law. If \(D_0(\infty)<D_0(0)\), the accumulated spreading time grows more slowly than it would under the initial transport prefactor, representing impairment or aging. If \(D_0(\infty)>D_0(0)\), the accumulated spreading time grows more rapidly, representing enhancement. If \(D_0(\infty)=D_0(0)\), Eq.~\eqref{eq:stretched_time_q_exponential_closed} reduces to \(s(t)=D_0(0)t\).

\section{Methodology and Results}
\label{sec:results}

This section applies the reduced bipolar plume model to the Sleipner CO$_2$ storage site. Section~\ref{subsec:sleipner_case_study} summarizes the field context and introduces the monitoring data used in the analysis. Section~\ref{subsec:layered_plume_geometry} defines the reduced layered representation of the nine interpreted plume accumulations. Section~\ref{subsec:image_derived_dataset} describes the construction of the image-derived dataset, including plume area, mean thickness, mobile CO$_2$ volume, equivalent radius, and propagated uncertainties. Section~\ref{subsec:area_thickness_volume_interpretation} uses these quantities to interpret the layer-wise redistribution of the plume through time. 
Section~\ref{subsec:large_plume_bipolar_test} examines centroid displacement to assess the applicability of radial and bipolar geometry to different layers.
 Finally, Section~\ref{subsec:large_plume_activation_fit} fits the large-plume radius law with a time-dependent transport prefactor to each layer and compares the activation models used for \(D_0(t)\).

\subsection{Case study, Sleipner site}
\label{subsec:sleipner_case_study}
 
Sleipner is located in the Norwegian North Sea, where CO$_2$ is separated from the produced natural-gas stream and injected through a dedicated deviated well into the Utsira Sand \cite{Baklid1996}. The Utsira Sand is a laterally extensive saline aquifer, approximately 200--300~m thick near Sleipner, with its top at about 800~m depth \cite{Chadwick2004a}. This thickness sets the vertical scale of the layered system considered here. Injection proceeded at approximately \(1~\mathrm{Mt\,yr^{-1}}\), with more than \(13~\mathrm{Mt}\) stored by late 2011 \cite{ChadwickEiken2013}, and this injection history provides the source term of the model. Plume evolution has been imaged principally by repeated 3D time-lapse seismic surveys \cite{Furre2017}, in which the thin CO$_2$ accumulations appear as bright sub-horizontal reflections \cite{Chadwick2004b}. Seabed gravity measurements give an independent constraint on the in-situ CO$_2$ density \cite{Nooner2007}, which we use to specify the density contrast between CO$_2$ and brine. From the seismic data we take two geometric observables for comparison with the model: the orientation of the layer long axes, which generally trends NNE--SSW \cite{Boait2012}, and the overall north--south extent of the plume, about \(4.4~\mathrm{km}\) by 2010 \cite{ringrose2026estimating}. Finally, the monitoring data show no evidence of CO$_2$ migration out of the storage reservoir \cite{ChadwickEiken2013}, which supports treating the system as closed to loss through the caprock, with the uppermost layer bounded above by the caprock.

\subsection{Layered plume-displacement geometry}
\label{subsec:layered_plume_geometry}
The Sleipner plume is represented as a stack of nine aquifer layers separated by caprock barriers. Each aquifer contains one laterally spreading CO$_2$ plume, while vertical migration between adjacent aquifers is simplified by a narrow channel through the overlying caprock. This produces a connected system of layer-centered Barenblatt-type plume geometries with variable plume volume.

For layer $i$, the reconstructed area, mean plume thickness, and area-equivalent radius are denoted by $A_i(t)$, $\bar h_i(t)$, and $R_i(t)$. They give the geometric volume and mobile invading-phase volume, respectively,
\begin{equation}
V_i^{\mathrm{geom}}=A_i\bar h_i,\qquad V_{I,i}=\phi_{I,i}A_i\bar h_i,\qquad R_i=\sqrt{A_i/\pi}.
\label{eq:sleipner_layer_volume_radius}
\end{equation}
The geometric volume $V_i^{\mathrm{geom}}$ is what the seismic-image reconstruction measures and what is tabulated below, in km$^3$. The mobile pore-fluid volume $V_{I,i}$, in the notation of Eq.~\eqref{eq:VI_from_h_bipolar}, requires the layer-dependent effective pore-volume fraction $\phi_{I,i}$. If that fraction is constant during the survey interval, its unknown magnitude can be absorbed into the fitted layer amplitude, without changing temporal exponents. In contrast, a time-varying $\phi_{I,i}$ would change the inferred source history and must be constrained independently.

\begin{figure}[t]
\centering
\includegraphics[width=\linewidth]{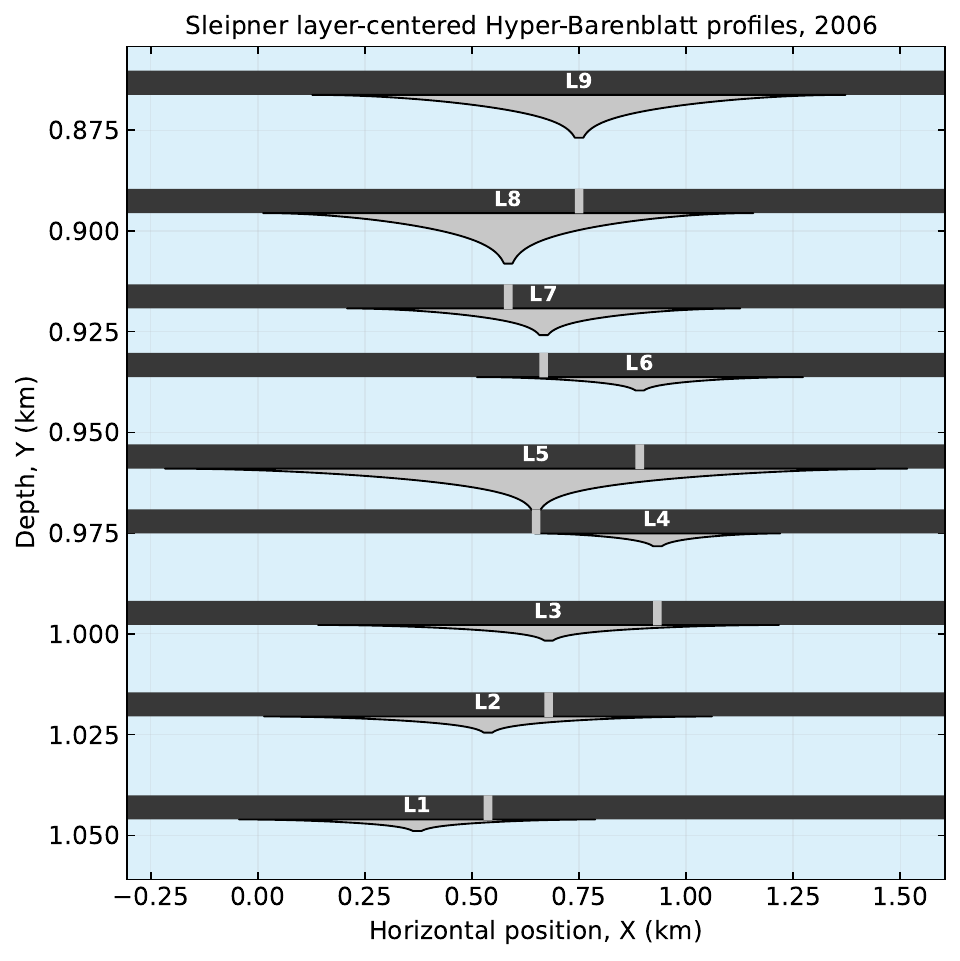}
\caption{Reduced layered representation of the Sleipner CO$_2$ plume. The model consists of nine aquifer layers separated by caprock barriers. Each gray lobe represents a radially symmetric Hyper--Barenblatt similarity profile with $q=0.5$ and $\alpha=1$, centered at the digitized layer position. The horizontal extent is determined by the measured plume area in 2006, while the profile amplitude is scaled using the measured mean thickness. The point-source singularity is regularized using a finite source radius of 10~m. The profiles provide a geometrical reconstruction rather than an exact solution of the coupled multilayer flow problem.
 Narrow gray channels indicate the simplified vertical connection between adjacent aquifers, producing a connected multilayer plume geometry with layer-dependent volume. The channels have a width of 20~m, corresponding to twice the source radius.}
\label{fig:sleipner_barenblatt_profiles}
\end{figure}

For illustration, a compact radial thickness field can be normalized to the measured mean thickness using a dimensionless profile $F_\alpha$:
\begin{equation}
h_i(r,t)=\frac{\bar h_i(t)}{2 I_{\alpha,i}}F_{\alpha,i}\!\left(\frac{r}{R_i(t)}\right),\qquad I_{\alpha,i}=\int_0^1F_{\alpha,i}(\eta)\eta\,d\eta.
\label{eq:sleipner_layer_barenblatt_profile}
\end{equation}
The equality $\pi R_i^2\bar h_i=2\pi\int_0^{R_i}h_i(r,t)r\,dr$ is then satisfied exactly. For conserved-volume radial spreading $F_{0,i}$ is the regular Barenblatt profile, whereas a layer supplied at a localized feeder with a power-law mobile-volume history requires the source-fed profile derived in Sec.~\ref{sec:hyper_barenblatt}. No individual Sleipner layer is assumed to follow the latter exactly: the supplied CO$_2$ may enter through distributed vertical connections, and the measured support is detection-threshold dependent. Figure~\ref{fig:sleipner_barenblatt_profiles} is a geometric schematic, not a direct reconstruction of the source-driven profile.

\subsection{Image-derived plume dataset}
\label{subsec:image_derived_dataset}
This subsection describes the digitization of the published figure in Ref.\cite{Boait2012} to recover quantitative area and CO$_2$ layer thickness values that were not reported in the original study. The figure contains 54 horizon--survey panels, in which colour represents seismic amplitude and, through the established amplitude--thickness relationship, CO$_2$ layer thickness.

We converted the raster image into physical area (km$^2$) and thickness (m) measurements at the pixel level. As these values are reconstructed from the figure, rather than measured directly from the underlying seismic data, they are subject to uncertainty at each stage of the conversion. We therefore quantify the uncertainty associated with the different steps of the digitization and propagate these contributions to the final area and thickness estimates. The following subsection describes the procedure and the individual uncertainty contributions.

The essential extraction steps and their resulting uncertainties are summarized here for reproducibility.

\subsubsection{Image-Derived Plume Area and Thickness: Reliability and Limitations}
\label{sec:extraction}
 
Plume footprints and thicknesses for the nine tracked CO$_2$ layers across
the six survey years (1999, 2001, 2002, 2004, 2006, 2008) were not
available as numerical data and were therefore reconstructed from the
published figures of Ref.~\cite{Boait2012}. Footprints were taken from the
composite multi-panel plume figure and converted to physical area using its
embedded 1~km scale bar. Thicknesses were recovered from Figure~4 of the
same reference, where thickness is encoded by a nonlinear color scale, by
matching each pixel's color to the figure's colorbar. All pixel-level
procedures (segmentation, calibration, interpolation, and uncertainty
propagation) are documented in Appendix~\ref{app:extraction}; this section
explains what the resulting numbers represent and how far they can be
trusted.

Panels with several disconnected components, and multi-year summaries for
each layer, are combined by pixel-count weighting. Each component or year
thus contributes in proportion to the plume area it represents, so the
aggregate value is the average thickness over plume area. We did not
use inverse-variance weighting because the per-pixel uncertainties
include interpretation allowances that are not purely statistical, and
weighting by them would give disproportionate influence to panels that
merely have small formal uncertainties (Appendix~\ref{app:pooling}).
 
The fraction of each panel derived from interpolation rather than direct
measurement was retained as a data-completeness diagnostic, and the
reconstruction was checked visually on representative panels
(Appendix~\ref{app:diagnostics}, Fig.~\ref{fig:qc-diagnostics}). In the
representative case examined (Plume~9, 2008), which was chosen because its
geometry is spatially discontinuous, the large majority of the panel
derives from direct measurement, with interpolation confined to a small
saturated region and the scattered well-marker locations. Uncertainty is
visibly higher near plume boundaries, within interpolated regions, and in
the small disconnected fragment, as expected for edge and interpolated
pixels. The enclosed white pixels reassigned to the plume interior appear
only as narrow gaps where two lobes nearly pinch together, which supports
treating them as artifacts of the color-scale threshold rather than true
gaps in the plume.
 
Four limitations should be kept in mind when interpreting the results.
First, the reported uncertainties describe the digitization and
reconstruction only; they do not include any uncertainty already present in
the published figures from which the data were extracted. Second, saturated
regions are floored at the scale maximum of 9~m, so thickness in strongly
saturated panels is more likely to be underestimated than overestimated.
Third, because interpolated pixels are assigned values from nearby measured
ones, the reconstruction cannot recover structure within a saturated region
or beneath a well marker, and the associated uncertainties inflate with
distance from measured data to reflect this. Fourth, the achievable spatial
resolution is set by the pixel size of the source figure, which limits the
accuracy of area estimates for small or thin plume fragments, where the
perimeter-to-area ratio, and hence the relative boundary uncertainty, is
largest.

\subsection{Interpretation of Area, thickness and Volume}
\label{subsec:area_thickness_volume_interpretation}
\begin{figure*}[t]
\centering
\includegraphics[width=\textwidth]{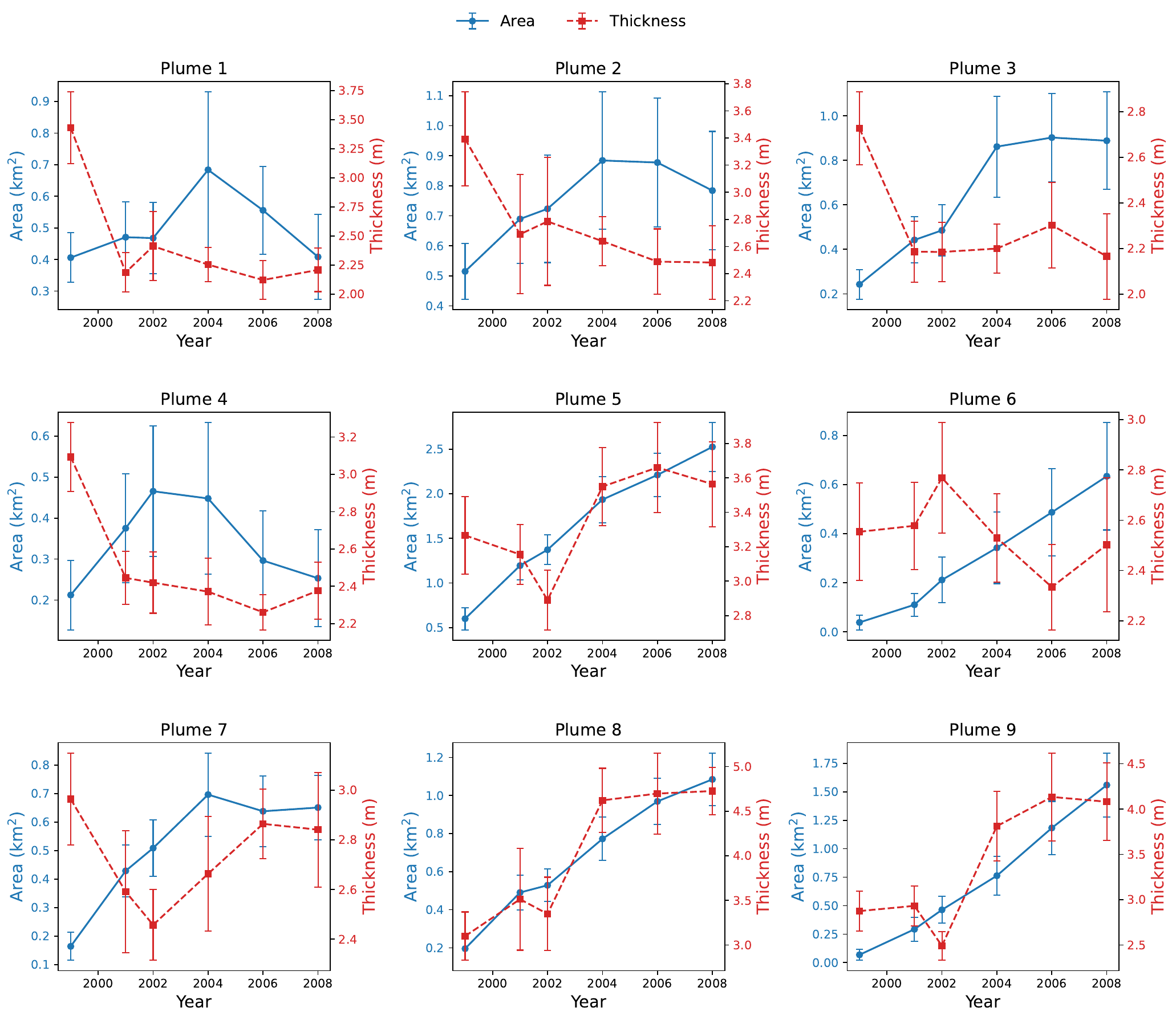}
\caption{Plume area (left axis, blue) and mean thickness (right axis,
red) versus survey year for each of the nine monitored plumes. Error
bars denote total propagated uncertainty (Eq.~\eqref{eq:se-total} for
thickness; area uncertainty propagated analogously from pixel-count
segmentation). Most plumes show a broadly monotonic increase in area
over time, while thickness trends are more variable across plumes,
reflecting differences in local injection and migration behavior.}
\label{fig:fati-area-thickness}
\end{figure*}

The layer-resolved trends in  Fig.~\ref{fig:fati-area-thickness} should be interpreted as the evolution of a thresholded seismic plume signal. Layer~1 is the deepest interpreted layer and Layer~9 is the uppermost layer. The sequence is therefore consistent with buoyancy-driven migration from the lower layers toward shallower traps, with the strongest late-time areal growth occurring in the intermediate and upper parts of the plume system. The total projected area increases from about \(2.4~{\rm km^2}\) in 1999 to about \(8.8~{\rm km^2}\) in 2008, but the expansion is not monotonic in every individual layer. Apparent reductions in mapped area, especially in some of the lower layers, should not be interpreted as a literal contraction of the full \(\mathrm{CO_2}\)-occupied region. They more likely indicate that parts of the layer have thinned below the effective image-detection threshold, while a smaller amount of \(\mathrm{CO_2}\) may still remain as residual gas, dissolved \(\mathrm{CO_2}\), or a sub-threshold separate phase. This distinction is important because the analysed support is the support of the visible plume signal, not the support of all \(\mathrm{CO_2}\) in the reservoir. \\

The area evolution differs qualitatively from the compact-support evolution of an ideal Barenblatt-type solution. In an isolated, mass-conserving spreading problem, the support expands monotonically even though the height profile may flatten with time. Here, each interpreted layer is not an isolated spreading system: \(\mathrm{CO_2}\) can enter from below, drain upward into overlying layers, spread laterally beneath a capillary barrier, dissolve into the resident brine, or become residually trapped. Consequently, the mapped area of a given layer can decrease if the local image-derived thickness falls below detectability over part of the layer, even while the total plume system continues to grow. The observed reductions in some lower-layer areas are therefore compatible with upward migration and redistribution of \(\mathrm{CO_2}\), rather than with a contradiction of the expected non-shrinking support in an ideal porous-medium spreading solution.

The mean image-derived thickness reflects the competition between vertical supply, lateral spreading, and loss from a given interpreted layer. A layer receiving a net influx of \(\mathrm{CO_2}\) from below can thicken if the additional volume is accommodated faster than the plume spreads laterally. Conversely, a layer can thin if lateral spreading dominates, if gas drains upward into a shallower layer, or if the visible signal falls below the effective detection threshold over part of the plume. This explains why the lower layers generally show declining mean thickness, while the upper layers, especially Layers~8 and~9, show pronounced late-time thickening. The behaviour is again consistent with a non-isolated plume system: the thickness of an individual layer depends on the balance between incoming flux, upward leakage, capillary trapping, and lateral redistribution, not only on the cumulative injected volume.\\
 
The layer-volume estimates in Table.~\ref{tab:layer-volume} combine these two effects. A layer contributes substantially to the separate-phase volume only when it has both a large projected area and a sufficiently large thickness. The deepest layers make relatively modest late-time contributions because their mean thickness decreases and parts of their mapped support become weak or undetectable. Layer~5 remains a major volumetric contributor because it combines persistent lateral extent with relatively large image-derived thickness. The upper layers become increasingly important after 2004, with Layers~8 and~9 showing both expanding support and increasing thickness. This pattern is consistent with progressive upward migration of \(\mathrm{CO_2}\) through the layered Utsira system and accumulation beneath shallower capillary barriers.

The total separate-phase \(\mathrm{CO_2}\) volume, obtained by summing the nine interpreted layers, increases approximately monotonically from about \(2.5~{\rm Mm^3}\) in 1999 to about \(9.4~{\rm Mm^3}\) in 2008. The more relevant dynamical result is the redistribution of separate-phase volume from the lower layers toward the intermediate and upper layers as injection proceeds.

\begin{table*}[t]
\centering
\caption{Layer-resolved CO$_2$ plume volume (in $10^6~\mathrm{m^3}$, i.e.\ $\mathrm{Mm^3}$) at each survey year, given as value $\pm$ uncertainty. Volumes are those of the thresholded seismic plume signal, not of all injected CO$_2$. The total is the sum over the nine layers; its uncertainty is obtained by adding the layer uncertainties in quadrature, assuming independent errors between layer.}
\label{tab:layer-volume}
\small
\begin{tabular}{crrrrrr}
\toprule
Layer & 1999 & 2001 & 2002 & 2004 & 2006 & 2008 \\
\midrule
1 & $0.446 \pm 0.095$ & $0.329 \pm 0.082$ & $0.361 \pm 0.098$ & $0.493 \pm 0.180$ & $0.377 \pm 0.099$ & $0.288 \pm 0.098$ \\
2 & $0.559 \pm 0.116$ & $0.594 \pm 0.160$ & $0.645 \pm 0.193$ & $0.747 \pm 0.199$ & $0.699 \pm 0.184$ & $0.623 \pm 0.171$ \\
3 & $0.212 \pm 0.060$ & $0.309 \pm 0.075$ & $0.339 \pm 0.083$ & $0.606 \pm 0.162$ & $0.665 \pm 0.156$ & $0.615 \pm 0.161$ \\
4 & $0.210 \pm 0.085$ & $0.294 \pm 0.105$ & $0.360 \pm 0.126$ & $0.340 \pm 0.143$ & $0.214 \pm 0.088$ & $0.193 \pm 0.091$ \\
5 & $0.628 \pm 0.137$ & $1.206 \pm 0.174$ & $1.270 \pm 0.172$ & $2.198 \pm 0.327$ & $2.589 \pm 0.337$ & $2.879 \pm 0.370$ \\
6 & $0.032 \pm 0.025$ & $0.091 \pm 0.039$ & $0.187 \pm 0.084$ & $0.277 \pm 0.119$ & $0.364 \pm 0.135$ & $0.508 \pm 0.183$ \\
7 & $0.155 \pm 0.047$ & $0.355 \pm 0.082$ & $0.400 \pm 0.082$ & $0.593 \pm 0.134$ & $0.585 \pm 0.117$ & $0.592 \pm 0.113$ \\
8 & $0.194 \pm 0.063$ & $0.551 \pm 0.136$ & $0.566 \pm 0.115$ & $1.142 \pm 0.190$ & $1.456 \pm 0.231$ & $1.640 \pm 0.228$ \\
9 & $0.063 \pm 0.045$ & $0.274 \pm 0.101$ & $0.369 \pm 0.096$ & $0.931 \pm 0.227$ & $1.565 \pm 0.359$ & $2.037 \pm 0.424$ \\
\midrule
\textbf{Total} & $\mathbf{2.498 \pm 0.246}$ & $\mathbf{4.004 \pm 0.341}$ & $\mathbf{4.498 \pm 0.368}$ & $\mathbf{7.327 \pm 0.588}$ & $\mathbf{8.514 \pm 0.635}$ & $\mathbf{9.374 \pm 0.699}$ \\
\bottomrule
\end{tabular}
\end{table*}

The uncertainty bars in Fig.~\ref{fig:fati-area-thickness}  quantify the propagated uncertainty associated with plume support and thickness reconstruction. Area uncertainty is largest, in relative terms, when the plume mask is small, fragmented, or strongly affected by boundary and artefact pixels. Thickness uncertainty is controlled by the reconstructed white or pale pixels; black pixels contribute to uncertainty in the mapped support but not to the thickness uncertainty. As a result, the relative volume uncertainty is largest for early or weakly expressed plume layers and decreases as the mapped plume becomes larger and more coherent. The observed trends--upward redistribution, thinning of parts of the lower plume, late thickening in the upper layers, and monotonic growth of total separate-phase volume--remain larger than the propagated uncertainty, although apparent local area reductions should be interpreted as thresholded image effects rather than definitive evidence of physical disappearance of \(\mathrm{CO_2}\).\\

\begin{figure}
    \centering
    \includegraphics[width=\linewidth]{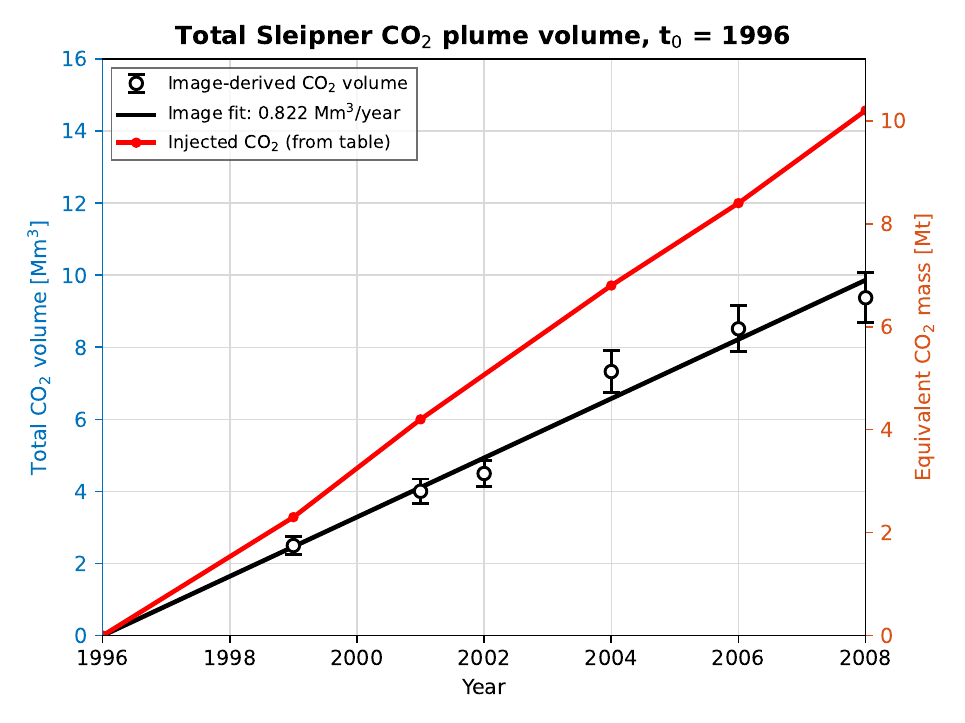}
    \caption{Total separate-phase CO$_2$ volume as a function of time, with $t_0=1996$ (start of injection).
Open circles show the image-derived volume (sum of the nine layers, $V=A\,h\,\phi\,S$ with
$\phi=0.4$ and $S=0.8$) with $\pm1\sigma$ uncertainty from the area and thickness
measurements. The black line is a least-squares fit constrained to pass through the origin
at $t_0$ (slope $0.822\pm0.024~\mathrm{Mm^3/yr}$). The red line is the injected volume reported by Ref.\cite{ringrose2026estimating}.}
    \label{fig:co2budget}
\end{figure}

\subsection{Geometric criterion for the large-plume bipolar regime}
\label{subsec:large_plume_bipolar_test}
When the injection history is not constant, a test based only on the growth exponent of the plume radius can be ambiguous. A more direct diagnostic is obtained from the geometry of the plume footprint. Let $A(t)$ be the observed plume area and define the area-equivalent footprint radius by
\begin{equation}
R_{\text{eq}}(t)=\left[\frac{A(t)}{\pi}\right]^{1/2}.
\label{eq:equivalent_radius_footprint}
\end{equation}
Let $X_c(t)$ be the centroid of the plume footprint projected onto  the selected axis joining the geometric poles, and let $X_c(t_0)$ be the centroid of the plume in 1999. We define the centroid displacement by
\begin{equation}
\Delta X(t)=|X_c(t)-X_c(t_0)|.
\label{eq:centroid_displacement}
\end{equation}
The dimensionless ratio
\begin{equation}
\Pi_X(t)=\frac{\Delta X(t)}{R_{\text{eq}}(t)}
\label{eq:centroid_displacement_ratio_observed}
\end{equation}
measures the centroid displacement relative to the observed plume size. Values $\Pi_X\ll1$ indicate that the plume footprint remains nearly centered on the injector, so a radial approximation is geometrically reasonable. Values $\Pi_X=O(1)$ indicate that the centroid displacement is comparable to the plume size; in this regime, radial symmetry is not a controlled approximation, and the plume geometry should be tested against a source--sink, or bipolar, description.

The bipolar model provides a useful reference curve for this diagnostic. For the branch associated with injection at the left focus, the injector is located at $x=-c$, with $c=L/2$, and the center of a bipolar circle of radius $R$ is
\begin{equation}
x_c(R)=-\sqrt{c^2+R^2}.
\label{eq:bipolar_center_from_radius_test}
\end{equation}
The displacement of the circle center from the injector is therefore $\Delta X=\sqrt{c^2+R^2}-c$, and the normalized displacement for an ideal bipolar circle is
\begin{equation}
\left(\frac{\Delta X}{R}\right)_{\mathrm{bip}}=\frac{\sqrt{1+(R/c)^2}-1}{R/c}=\frac{R}{\sqrt{c^2+R^2}+c}.
\label{eq:bipolar_centroid_ratio}
\end{equation}
Equation~\eqref{eq:bipolar_centroid_ratio} should be interpreted as a geometric reference curve for an ideal bipolar circle. For $R\ll c$, one obtains $(\Delta X/R)_{\mathrm{bip}}\simeq R/(2c)=R/L$, so the centroid displacement is small and the plume appears nearly radial. For $R\gg c$, the ideal bipolar-circle prediction gives $(\Delta X/R)_{\mathrm{bip}}\to1$, meaning that the center displacement becomes comparable to the circle radius.

For observed plume footprints, however, $R_{\text{eq}}$ is an area-equivalent radius rather than the exact radius of a bipolar circle. The observed footprint may also be elongated, asymmetric, or affected by heterogeneity and threshold-controlled migration. Therefore, the relevant diagnostic is not whether $\Pi_X$ is bounded by the ideal curve, but whether $\Pi_X$ remains small or becomes of order one. If $\Pi_X\ll1$, the observed footprint is approximately centered and radial spreading is a reasonable geometric approximation. If $\Pi_X=O(1)$, the centroid displacement is comparable to the footprint size, and source--sink geometry is dynamically relevant.

In practice, the measured pair $(R_{eq}(t),\Delta X(t))$ can be compared with the ideal bipolar-circle reference in Eq.~\eqref{eq:bipolar_centroid_ratio}. This comparison is independent of the injection history: variable injection affects the rate at which $R_{eq}(t)$ evolves, whereas $\Pi_X(t)$ tests the geometry of the footprint itself.

\begin{figure*}[t]
    \centering
    \includegraphics[width=\linewidth]{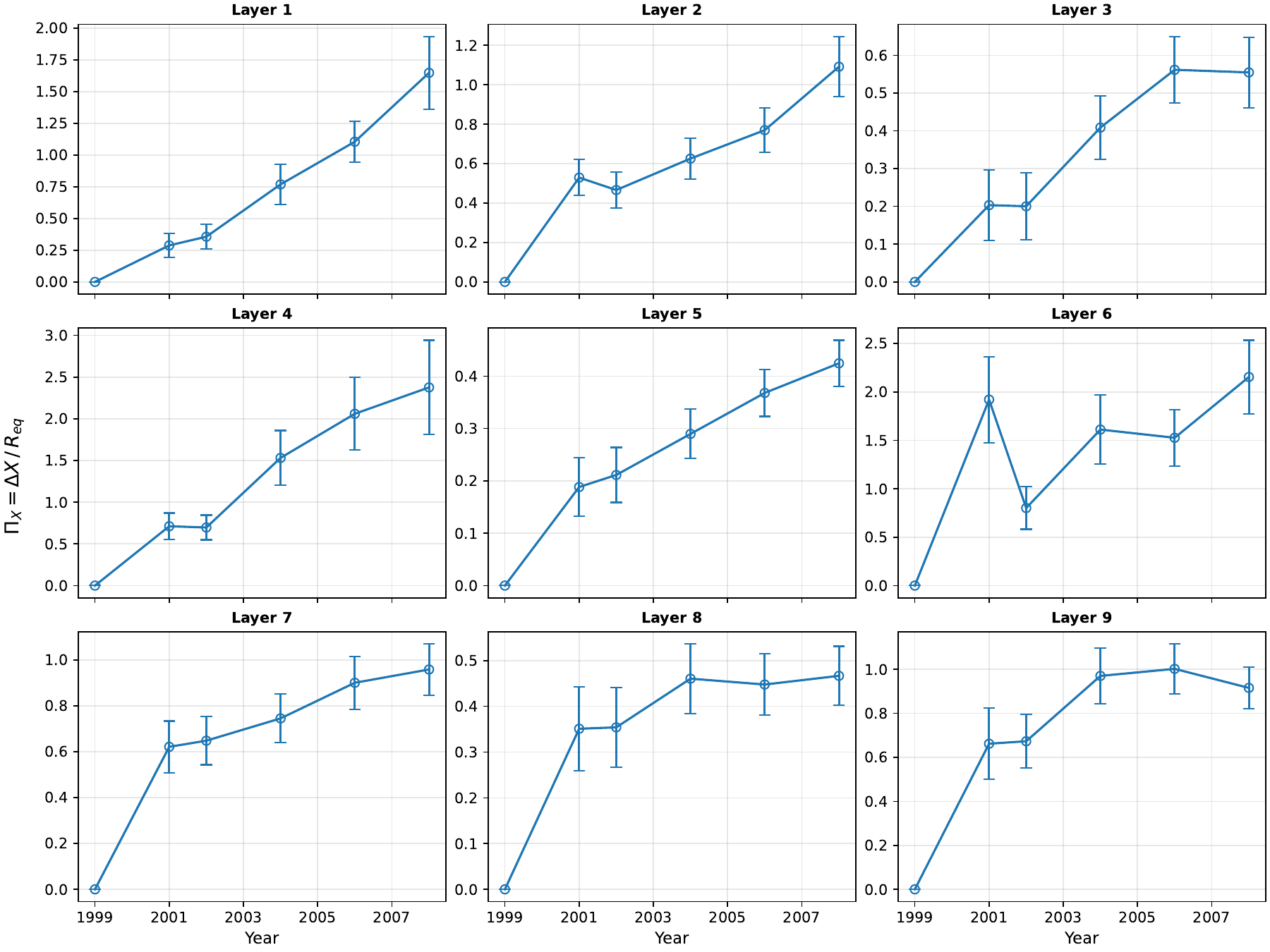}
 \caption{Centroid displacement normalized by the equivalent plume radius, $\Pi_x = \Delta X / R_{eq}$, for each layer. Error bars are
first-order propagated uncertainties (Appendix~\ref{app:error_propagation}). }
    \label{fig:centroid_displacement}
\end{figure*}

Fig.~\ref{fig:centroid_displacement} gives the normalized centroid
displacement $\Pi_X=\Delta X/R_{eq}$ for each layer and survey year, with
$\Delta X$ the distance of the footprint centroid from the injector,
 projected onto the selected reference axis. 
 Uncertainties
on $\Pi_X$ were propagated to first order from the centroid and area
uncertainties; the procedure and its limitations are given in
Appendix~\ref{app:error_propagation}.

Here, $\Pi_X = O(1)$ is taken to mean $0.6 \lesssim \Pi_X \lesssim 1.5$, i.e.\ within a factor of two of unity. We classify the layers according to their $\Pi_X$ values as follows:

\paragraph{Growth in place ($\Pi_X \lesssim 0.6$).}
Layers 3, 5 and 8 remain below about $0.6$ throughout the record (maxima of $0.56$, $0.42$ and $0.47$, respectively). Their centroids move by less than one radius, so the 2008 footprints overlap substantially with those of 1999. For these layers the dominant change is expansion about a nearly fixed position rather than lateral migration. Layer~5, which has the largest $R_{eq}$ ($0.44$--$0.90$\,km), shows the smallest normalized displacement.

\paragraph{Moderate displacement ($\Pi_X \approx 1$).}
Layers 2, 7 and 9 increase steadily and reach $\Pi_X \approx 1$ by 2008. Layer~9 levels off near unity after 2004, because $R_{eq}$ ($0.49 \rightarrow 0.71$\,km) and $\Delta X$ ($0.48 \rightarrow 0.65$\,km) grow together. For Layers 2 and 7, $R_{eq}$ is nearly constant after 2004 (about $0.45$--$0.53$\,km), so the increase in $\Pi_X$ reflects a real increase in $\Delta X$ ($0.33 \rightarrow 0.55$\,km and $0.35 \rightarrow 0.44$\,km, respectively).

\paragraph{Large displacement ($\Pi_X \gtrsim 1.5$).}
Layers 1, 4 and 6 show the strongest displacement, with $\Pi_X$ between $1.65$ and $2.38$ in 2008. Layer~4 passes $\Pi_X = 2$ in 2006, and Layer~1 rises from $0.29$ to $1.65$, the largest relative increase in the data set. Two qualifications apply:
\begin{itemize}
  \item For Layers~1 and~4, $R_{eq}$ decreases after 2004
($0.466 \rightarrow 0.360$\,km and $0.378 \rightarrow 0.284$\,km,
respectively) while $\Delta X$ keeps increasing. Between 2004 and 2008,
$R_{eq}$ falls by 23\% and 25\% while $\Delta X$ grows by 66\% and 17\%,
so the shrinking denominator contributes substantially to the rise in
$\Pi_X$, especially in Layer~4. $\Delta X$ and $R_{eq}$ should therefore be
reported separately.
  \item Layer~6 has a very small reference radius in 1999 ($R_{eq} = 0.111$\,km), so
$\Pi_X$ is sensitive to both area and centroid errors. Because all years are
referenced to the same 1999 centroid, an error in that centroid acts as a
common offset for the whole layer rather than as independent noise, and is not
captured by the plotted error bars. The non-monotonic sequence should
therefore be interpreted with caution.
\end{itemize} 
In Layer~4 (2004--2008) and Layer~6 (2008), $\Pi_X > 1$ persists after
removing the common $x$-offset and cannot be reproduced by an ideal bipolar
circle; in Layer~6 the 2004 and 2006 values are only marginal. Because
$R_{eq}$ is an area-equivalent radius and $\Pi_X$ is measured from the 1999
centroid, an elongated or asymmetric footprint can give $\Pi_X > 1$ even when
the injector remains inside the plume. Heterogeneity, buoyant migration along
the caprock and threshold-controlled edge detection can produce the same
signature.

\subsection{Source histories and implications for similarity scaling}
\label{subsec:sleipner_hyper_source_history}

The mobile-volume history entering the Hyper--Barenblatt equation is $V_{I,i}(t)=\phi_{I,i}A_i(t)\bar h_i(t)$ for each layer, subject to the constant-$\phi_{I,i}$ approximation. Net volume addition to an individual layer is not equal to the well injection rate into the full Utsira formation: it includes vertical supply from other layers, upward migration out of the layer, dissolution, and loss of the mapped mobile signal below the seismic detection threshold. Accordingly, the source histories cannot be assumed to satisfy a universal $V_{I,i}(s)\propto s$ law.

Equation~\eqref{eq:hyper_alpha_effective} provides the direct diagnostic for a power-law source: the inferred $\alpha_{\mathrm{eff},i}$ must be nearly constant, using the same $D_{0,i}(t)$ as the radius model. The six survey years per layer, the unknown mobile pore-volume fractions, and uncertainty in layer onset times limit the accuracy of derivatives of $V_{I,i}$. A fit to the accumulated volume and radius therefore provides a useful description of observations but does not independently validate an exact Hyper--Barenblatt solution. In particular, a measured area decrease may arise from seismic detection limits rather than a moving mathematical support shrinking in the exact PME.

The source-driven radial profile has a nonuniform near-feeder thickness, whereas the classical Barenblatt shape used previously is smooth at the origin. The resulting difference matters for interpreting plume thickness and for evaluating the normalization coefficient of a radius law. In the large-plume bipolar limit the exponent is given by Eq.~\eqref{eq:large_plume_hyper_exponents}, but the appropriate amplitude must be determined by matching the source flux to the full bipolar geometry. These are theoretical changes to the fitting interpretation; they do not constitute a new fit to the digitized data.

\subsection{Large-plume fitting with an activation law}
\label{subsec:large_plume_activation_fit}

Previous studies of the
Sleipner plume have described this growth using fixed, single-exponent
scalings: $R^2 \propto (t-t_0)$, appropriate for a plume whose growth
decelerates at late times, and $R^2\propto (t-t_0)^2$, appropriate for
steady radial expansion at early times \cite{Boait2012}. Each captures one
regime of plume behavior but not both, because neither allows the growth
exponent to respond to the injection history itself -- and so neither can
represent a plume whose spreading rate evolves as the balance between
ongoing injection and buoyant relaxation shifts over time. 

We use the image-derived raw dataset described in Sec.~\ref{subsec:image_derived_dataset} for exploring radius expansion of each plume. For each monitored layer \(i\), 
the plume area $A_i(t)$ and reconstructed geometric plume volume $V_i^{\mathrm{geom}}(t)$ are shifted
 to a layer-specific onset time \(t_0^{(i)}\), estimated by polynomial extrapolation of the area time series. Where this extrapolation yielded an onset before the 1996 injection start, $t_0^{(i)}$, was set to 1996. We define
\[
\tau=t-t_0^{(i)},\qquad R_i(\tau)=\sqrt{\frac{A_i(t)}{\pi}},
\]
where \(R_i\) is the equivalent plume radius inferred from the monitored plume footprint. 
The measured volume is denoted by $V_i^{\mathrm{geom}}(\tau)$. In the theoretical source balance, $V_{I,i}=\phi_{I,i}V_i^{\mathrm{geom}}$; the original numerical fits used the geometric volume, so the unknown constant pore-volume factor is incorporated into their fitted amplitude $B_{l,i}$. Data points with zero radius or zero reconstructed volume are excluded.

In the large-plume bipolar limit, the exact source-dependent exponent is Eq.~\eqref{eq:large_plume_hyper_exponents}. The data analysis below retains the original quasi-self-similar fitting form for the measured geometric layer volume,
\[
R_i(\tau)=B_{l,i}\,[V_i^{\mathrm{geom}}(\tau)]^{\alpha_q}s_i(\tau)^{\gamma_q},
\]
with $\alpha_q$ and $\gamma_q$ defined in Eq.~\eqref{eq:large_plume_barenblatt_exponents}. The fitted $B_{l,i}$ refers to the measured geometric volume used to obtain the existing tables. If $\phi_{I,i}$ is constant, the corresponding physical law expressed in terms of $V_{I,i}=\phi_{I,i}V_i^{\mathrm{geom}}$ has an amplitude changed by the constant factor $\phi_{I,i}^{-\alpha_q}$. For an exact power-law source, the amplitude would also depend on $\alpha_i$ and the source-compatible profile; here it is fitted freely.

For a trial $q$, the original fitting transformation is
\[
\widetilde{s}_i(\tau;q)=\left[\frac{R_i(\tau)}{[V_i^{\mathrm{geom}}(\tau)]^{\alpha_q}}\right]^{1/\gamma_q}=B_{l,i}^{\,3-2q}s_i(\tau).
\]
This equality defines the adopted fitting model, not an exact consequence of the source-fed PDE for arbitrary histories.

A direct procedure would be to fit \(\widetilde{s}_i(\tau;q)\) for each trial value of \(q\) and then select the value of \(q\) that maximizes the average coefficient of determination in the transformed variable. This procedure is useful as a diagnostic, but it is not the most robust selection criterion. The transformation itself depends on \(q\), and therefore the error structure in \(\widetilde{s}_i\) changes as \(q\) is varied. Moreover, the observed quantity is the plume radius \(R_i(\tau)\), not the transformed variable \(\widetilde{s}_i\). We therefore fit the auxiliary stretched time but select \(q\) using the reconstructed plume radius.

In the time-stretched PME, the physical time $t$ is replaced by an effective diffusion time $s(t)$, which represents the cumulative transport capacity of the reservoir. 
This formulation is useful when the apparent diffusivity evolves because of geochemical, mechanical, biological, or chemical-EOR processes. 
Rather than modelling all pore-scale mechanisms explicitly, their net effect is represented through the growth law of $s(t)$. 
If $s(t)$ grows more slowly than $t$, the plume experiences transport degradation; if $s(t)$ grows faster than $t$, the plume experiences transport enhancement. 
For fitting, the absolute initial scale $D_{0,i}(0)$ is absorbed into the amplitude $B_{l,i}$; the activation model is written in normalized form as

\[
D_{0,i}(\tau)=D_{0,i}(0)\left[\lambda_i+(1-\lambda_i)e_{q_{a,i}}\!\left(-\frac{\tau}{t_{a,i}}\right)\right],
\]
where \(0\le\lambda_i\le1\) is the long-time mobility fraction, \(t_{a,i}\) is the activation time, and \(q_{a,i}\) controls the relaxation law. The corresponding closed-form model for the auxiliary stretched time is
\begin{equation}
   \widetilde{s}_i^{\mathrm{model}}(\tau;q)=B_{l,i}^{\,3-2q}\left[\lambda_i\tau+(1-\lambda_i)I_{q_{a,i}}(\tau)\right]. \label{eq:image_auxiliary_stretched_time_fit_general}
\end{equation}

Here \(B_{l,i}\), \(\lambda_i\), \(q_{a,i}\), and \(t_{a,i}\) are fitted separately for each layer, while \(q\) is treated as a common nonlinear spreading exponent. The function \(I_{q_a}\) is the closed-form primitive of the \(q_a\)-exponential activation factor, calculated in \eqref{Eq.integralevaluation}.

This expression is fully explicit and does not require numerical integration during the fitting procedure. The case \(q_a\rightarrow1\)  corresponds to exponential relaxation (Model $\mathsf{A}$), \(q_a>1\) gives algebraic relaxation (Model $\mathsf{B}$), and \(q_a=2\) gives an inverse-time relaxation of \(D_0\), producing a logarithmic contribution to the stretched time (Model $\mathsf{C}$). For Model $\mathsf{B}$ we
restrict $q_a \in [1.001, 15]$ to exclude the singular case $q_a = 1$ while
remaining within the branch justified above.

 Uncertainties are propagated from the measured plan-view area $A_i$
and mean thickness $\bar{h}_i$, assumed independent. Using $R\propto A^{1/2}$
and $V\propto A\bar{h}$, the auxiliary variable scales as
$\tilde{s}\propto A^{1/2}\bar{h}^{q-1}$, so
\begin{equation}
  \frac{\Delta \tilde{s}}{\tilde{s}}=
  \sqrt{\left(\tfrac12\frac{\Delta A}{A}\right)^2+\big((1-q)\,\frac{\Delta \bar{h}}{\bar{h}}\big)^2},
  \qquad
  \frac{\Delta R}{R}=\tfrac12\,\frac{\Delta A}{A} .
\end{equation}

For each trial value of \(q\), the transformed data \(\widetilde{s}_i(\tau;q)\) are fitted with \(\widetilde{s}_i^{\mathrm{model}}(\tau;q)\). For each layer $i$, the parameter vector
$\theta_i = (B_l, \lambda, t_a\,[, q_a])$ are estimated by weighted nonlinear
least squares, which finds
\begin{equation}
    \hat{\theta}_i = \operatorname*{arg\,min}_{\theta}\
    \sum_{k=1}^{N_i}
    \left(\frac{\tilde{s}_{i,k} - \tilde{s}_i^{\mathrm{model}}(\tau_k; \theta)}
    {\sigma_{\tilde{s},i,k}}\right)^{\!2},
\end{equation}
where the sum runs over the $N_i$ survey points available for layer $i$. The fitted auxiliary stretched time is then used to reconstruct the plume radius:
\[
\widehat R_i(\tau;q)=[V_i^{\mathrm{geom}}(\tau)]^{\alpha_q}\left[\widetilde{s}_i^{\mathrm{model}}(\tau;q)\right]^{\gamma_q}.
\]
The fit quality is evaluated in the original radius variable,
\[
R_{w,i}^2(q)=1-\frac{\sum_n w_n\left[R_i(\tau_n)-\widehat R_i(\tau_n;q)\right]^2}{\sum_n w_n\left[R_i(\tau_n)-\overline R_i\right]^2},
\]
with weights $w_n = 1/\sigma_{R,i,n}^2$ and weighted mean
$ \overline{R_{w,i}} = \sum_n w_n R_{i,n} / \sum_n w_n $. The optimal nonlinear exponent is selected by maximizing the average reconstruction quality over all monitored layers:
\[
q^\ast=\arg\max_{0\leq q<1}\frac{1}{N_L}\sum_{i=1}^{N_L}R_i^2(q).
\]

This fitting strategy separates the global nonlinear spreading exponent \(q\) from the layer-dependent activation parameters. The exponent \(q\) controls how plume spreading depends on thickness in the large-plume regime, while \(B_{l,i}\), \(\lambda_i\), \(q_{a,i}\), and \(t_{a,i}\) encode layer-specific material evolution and mobility loss or enhancement.
\begin{table*}[t]
\centering
\caption{Fitted parameters and goodness-of-fit statistics for Model $\mathsf{A}$
($q_a\to1$), Model $\mathsf{B}$ (general $q_a$), and Model $\mathsf{C}$ ($q_a=2$ fixed) across
all layers. The spreading exponent $q$ was selected separately for each
model by maximizing the mean per-layer weighted $R^2_w$, evaluated for the
physical plume radius $R(t)$, over $0\le q\le1$; each model is fit at its
own optimum (shown below the model headings). For Model~$\mathsf{C}$ the optimum lies
at the lower edge of the scanned range.}
\label{tab:model_comparison}
\resizebox{\textwidth}{!}{%
\begin{tabular}{c|cccc|ccccc|cccc}
\hline
 & \multicolumn{4}{c|}{Model $\mathsf{A}$ ($q_a\to1$)} & \multicolumn{5}{c|}{Model $\mathsf{B}$ (general $q_a$)} & \multicolumn{4}{c}{Model $\mathsf{C}$ ($q_a=2$)} \\
 & \multicolumn{4}{c|}{$q=0.165$ ($\alpha_q=0.3127$, $\gamma_q=0.3745$)} & \multicolumn{5}{c|}{$q=0.175$ ($\alpha_q=0.3113$, $\gamma_q=0.3774$)} & \multicolumn{4}{c}{$q=0$ ($\alpha_q=\gamma_q=1/3$)} \\
\hline
Layer & $B_l$ & $\lambda$ & $t_a^{\,b}$ [yr] & $R^2_w$ & $B_l$ & $\lambda$ & $t_a^{\,b}$ [yr] & $q_a$ & $R^2_w$ & $B_l$ & $\lambda$ & $t_a^{\,b}$ [yr] & $R^2_w$ \\
\hline
1        & 4.906   & 0.0000 & 3.1747 & 0.7801 & 4.993   & 0.0000 & 3.1469 & 1.0010 & 0.7805 & 4.562   & 0.0000 & 0.7381 & 0.6678 \\
2        & 5.015   & 0.0000 & 3.4058 & 0.9841 & 5.104   & 0.0000 & 3.3819 & 1.0010 & 0.9841 & 4.620   & 0.0000 & 0.8034 & 0.9602 \\
3        & 6.382   & 0.0754 & 1.3673 & 0.9944 & 7.150   & 0.0000 & 0.6134 & 1.8524 & 0.9954 & 5.510   & 0.0000 & 0.4917 & 0.9961 \\
4$^{a}$  & 5.094   & 0.0000 & 2.3469 & 0.9326 & 5.183   & 0.0000 & 2.3328 & 1.0010 & 0.9318 & 4.903   & 0.0000 & 0.4443 & 0.9011 \\
5        & 6.149   & 0.0236 & 2.1617 & 0.9965 & 6.262   & 0.0243 & 2.1557 & 1.0010 & 0.9966 & 6.447   & 0.0000 & 0.2490 & 0.9906 \\
6        & 13.669  & 0.0176 & 0.0384 & 0.9982 & 13.025  & 0.0213 & 0.0467 & 1.0010 & 0.9982 & 136.413 & 0.0000 & 0.0000 & 0.9984 \\
7        & 6.142   & 0.0000 & 1.5319 & 0.9950 & 6.252   & 0.0000 & 1.5298 & 1.0010 & 0.9950 & 6.559   & 0.0000 & 0.1477 & 0.9730 \\
8        & 6.109   & 0.0229 & 1.0425 & 0.9957 & 6.216   & 0.0233 & 1.0449 & 1.0010 & 0.9958 & 10.285  & 0.0000 & 0.0177 & 0.9904 \\
9        & 4.865   & 0.0868 & 2.3978 & 0.9933 & 4.940   & 0.0890 & 2.3962 & 1.0010 & 0.9934 & 4.355   & 0.0000 & 0.7703 & 0.9914 \\
\hline
Mean $R^2_w$ & \multicolumn{3}{c}{} & 0.9633 & \multicolumn{4}{c}{} & 0.9634 & \multicolumn{3}{c}{} & 0.9410 \\
\hline
\multicolumn{14}{l}{\footnotesize $^{a}$ Year 2008 excluded from the fit for layer 4.}\\
\multicolumn{14}{l}{\footnotesize $^{b}$ $t_a$ is restricted to $[0,10]$ yr.} \\
\end{tabular}}
\end{table*}
\begin{figure}
    \centering
    \includegraphics[width=\linewidth]{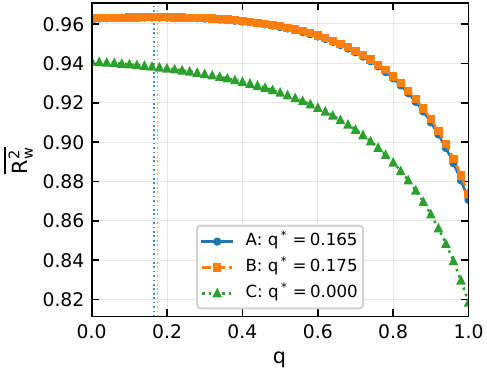}
    \caption{Scan of the optimal $q$ for each model ($\mathbf{A}$, $\mathbf{B}$ and $\mathbf{C}$).
The mean per-layer $\overline{R_w^2}$, evaluated for the plume radius $R(t)$, is plotted
against $q$, with each model scanned separately. Dotted vertical lines mark the value of
$q$ that maximizes $\overline{R_w^2}$ for each model: $q=0.165$ for $\mathbf{A}$,
$q=0.175$ for $\mathbf{B}$ and $q=0$ for $\mathbf{C}$. Models $\mathbf{A}$ and $\mathbf{B}$
are nearly indistinguishable, with a broad, shallow maximum near $q\approx0.17$, while
$\overline{R_w^2}$ for model $\mathbf{C}$ is lower everywhere and decreases monotonically
with $q$, so its optimum lies at the boundary $q=0$.}
    \label{fig:q-scan}
\end{figure}
\begin{figure*}[t]
    \centering
    \includegraphics[width=\linewidth]{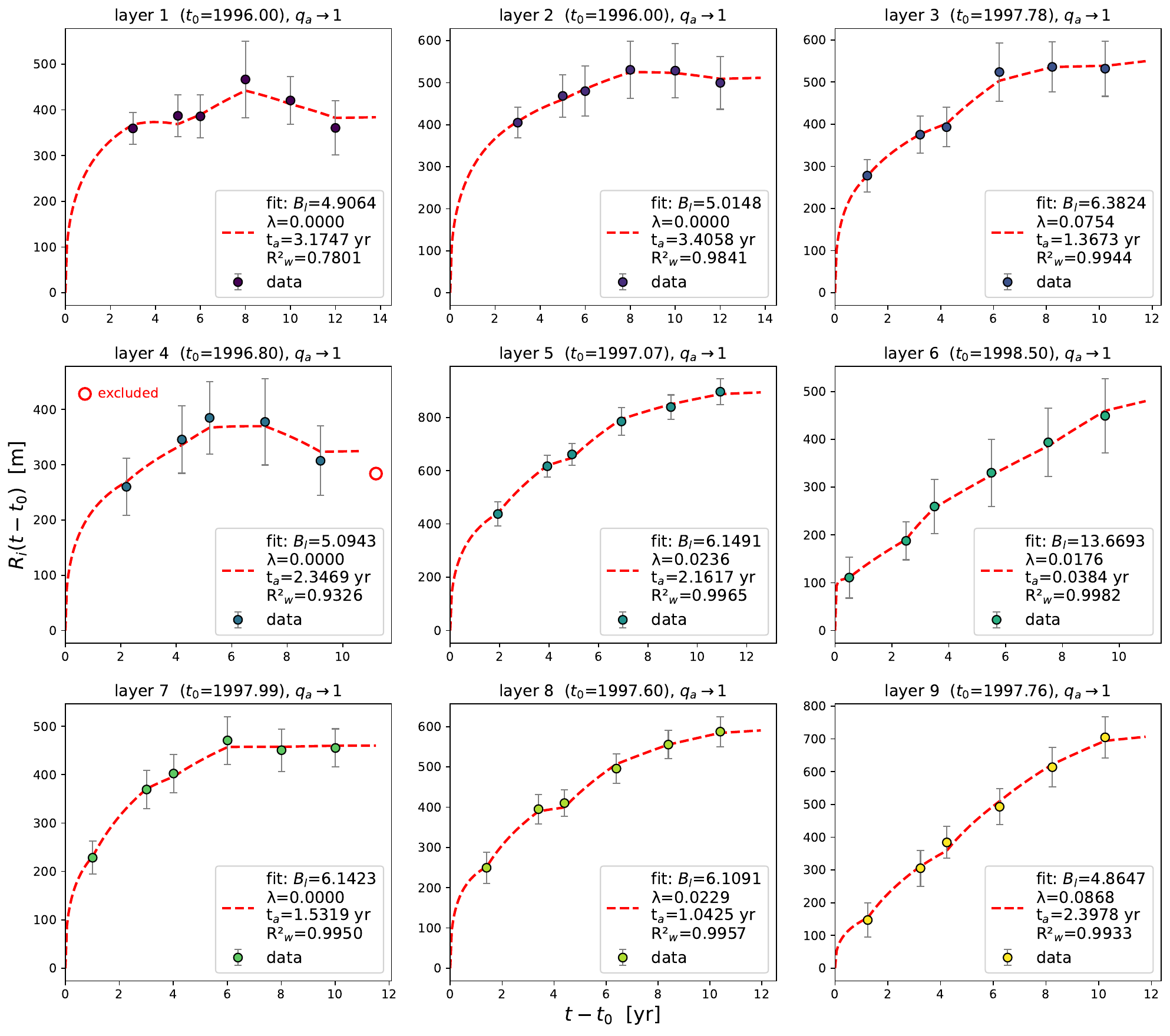}
\caption{Temporal evolution of the plume radius $R(t)$, fitted with the
    large-plume model
$R_i(\tau,q) = B_{l,i}[V_i^{\mathrm{geom}}(\tau)]^{\alpha_q}\left[\lambda_i\tau+(1-\lambda_i)t_{a,i}(1-e^{-\tau/t_{a,i}})\right]^{\gamma_q},$
    where $B_l$ is a scaling amplitude, $t_a$ is the activation time, and
    $\lambda = D_0(\infty)/D_0(0)$ is the ratio of long-time to short-time
    spreading diffusivity; values of $\lambda < 1$ indicate long-time
    impairment of the spreading rate. The exponent $q = 0.165$ maximizes the
    weighted residuals and yields the highest weighted coefficient of
    determination, $R_w^2$. The onset time $t_0$, marking the start of
    plume growth, was obtained by extrapolating the fitted plume-area
    growth curve back to zero. Red circle shows the excluded data from the process of fitting. 
}\label{fig:fitting_exp_largeplume_radius}
\end{figure*}

Starting from $q_{\min} = 0$, we repeat the fit of
Eq.~\eqref{eq:image_auxiliary_stretched_time_fit_general} (for all three models separately) and
recompute $R^2_{\mathrm{mean}}$ at each step, incrementing $q$ by
$\delta q = 0.02$ up to $q_{\max} = 1$. The value $q^\ast$ maximizing
$R^2_{\mathrm{mean}}$ on this coarse grid is then refined by a second scan
over $[q^\ast - 0.1,\, q^\ast + 0.1]$ with step size $\delta q = 0.005$,
yielding a precise estimate of the optimal exponent for each model. One survey point
(layer 4, 2008) was excluded from all fits as an outlier. The optimal
exponents are $q^\ast_A = 0.165$ ($\alpha_q = 0.3127$, $\gamma_q = 0.3745$),
$q^\ast_B = 0.175$ ($\alpha_q = 0.3113$, $\gamma_q = 0.3774$), and
$q^\ast_C = 0$ ($\alpha_q = \gamma_q = 1/3$). For Models~$\mathsf{A}$ and~$\mathsf{B}$ the optima
nearly coincide, and $R^2_{\mathrm{mean}}$ is almost flat around them, so the exponent
is essentially insensitive to the choice between exponential and general
relaxation. For Model~$\mathsf{C}$, $R^2_{\mathrm{mean}}$ decreases monotonically with
$q$, from 0.941 at $q=0$ to 0.819 at $q=1$, so its optimum lies at the lower
edge of the scanned range rather than at an interior maximum (Fig.\ref{fig:q-scan}). Each model is
reported in Table~\ref{tab:model_comparison} at its own optimum, and we adopt
$q = 0.165$, the optimum of Model~$\mathsf{A}$, 
as the nonlinear diffusivity exponent for the existing quasi-self-similar fits to all subsequent analysis (Fig.~\ref{fig:fitting_exp_largeplume_radius}).

 The fitted parameters and
goodness-of-fit statistics for all three models are summarized in
Table~\ref{tab:model_comparison}. Across the nine layers, Models $\mathsf{A}$ and $\mathsf{B}$
achieve essentially identical mean weighted coefficients of determination
($\overline{R^2_w}=0.9633$ and $0.9634$, respectively), while Model $\mathsf{C}$ performs
noticeably worse ($\overline{R^2_w}=0.9410$). Because each model is fitted at
its own optimal $q$, this deficit is not an artifact of tuning $q$ to
Model~$\mathsf{A}$. It comes mainly from layer~1 ($R^2_w=0.668$ versus $0.780$ in
Model~$\mathsf{A}$), with smaller deficits in layers 2, 4, and~7 (0.02--0.03).
Notably, when $q_a$ is allowed to vary freely
in Model $\mathsf{B}$, it converges to the lower edge of the search range,
$q_a\approx1.001$, for eight of the nine layers -- rather than to an
interior optimum -- with only layer 3 favoring an interior value,
$q_a\approx1.85$. This boundary convergence indicates that for most
layers the data show no statistical preference for any relaxation shape
other than simple exponential decay: the simple exponential relaxation
model provides an adequate and parsimonious description of the diffusivity
evolution for most layers, and the modest improvement offered by the
general $q_a$ model is not justified by the additional free parameter
except possibly in layer 3.

The preferred value $q=0.165$ from the exponential model was obtained using the quasi-self-similar radius relation, with an unconstrained amplitude for each layer. It is therefore not yet an estimate based on solving the prescribed-source Hyper--Barenblatt boundary-value problem. The source-dependent analysis changes the profile and its normalization and may change the inferred $q$ when the fitting is repeated with the observed $dV_{I,i}/dt$ and the full bipolar operator. We do not claim that the fitted value is invariant under that revision. Moreover, the broad maximum in the $q$ scan and the independent fitting of temporal activation parameters limit the precision with which $q$ can be identified from radius data alone.

Layer 3 is the one case in which the alternative relaxation shapes
outperform Model~$\mathsf{A}$. Model~$\mathsf{B}$ raises $R^2_w$ from 0.9944 to 0.9954 and
Model~$\mathsf{C}$ to 0.9961, and both do so by moving to $\lambda=0$ and reducing
$t_a$ from 1.367 to 0.613 and 0.492~yr, respectively, so the change in shape
trades off against the other relaxation parameters rather than revealing an
independent feature of the data. Model~$\mathsf{C}$ has the same number of free
parameters as Model~$\mathsf{A}$, so its small advantage here cannot be attributed to
extra flexibility, but it is isolated: Model~$\mathsf{C}$ is worse than Model~$\mathsf{A}$ in
seven of the nine layers. With only five or six survey points per layer, gains
of order $10^{-3}$ in $R^2_w$ do not clearly justify preferring either
alternative.

Layer~6 illustrates parameter non-identifiability in Model~$\mathsf{C}$. The three models obtain essentially indistinguishable values of $R_w^2$, but Model~$\mathsf{C}$ has a very large fitted amplitude $B_l=136.413$ with $t_a\to0$, compared with $B_l=13.669$ in Model~$\mathsf{A}$. The amplitude is not independently determined by a measured Sleipner injector--extractor distance; it absorbs the geometry, diffusivity scale, mobile pore-volume factor, and source-profile normalization. The extreme fit therefore indicates degeneracy between $B_l$ and $t_a$, not evidence for a physically meaningful source separation. In conjunction with the small overall improvement achieved by Model~$\mathsf{B}$, this favors retaining the simpler exponential activation for the present descriptive analysis.

In Model $\mathsf{A}$, the activation parameter $\lambda$ vanishes ($\lambda = 0$) for
Layers~1, 2, 4, and~7, so that $\tilde{s}(t)$ for these layers follows a purely
saturating (exponential) form, $\tilde{s} \to B_l^{3-2q}\,t_a$ as $t \to \infty$:
lateral spreading plateaus at long times, with no residual linear growth.
For the remaining layers (3, 5, 6, 8, and~9), $\lambda$ is small but nonzero
(0.02--0.09), so $\tilde{s}(t)$ retains a small long-time linear growth,
superposed on the saturating component.

Differentiating the fitted model gives the instantaneous growth rate of
$\tilde{s}(t)$,
\begin{equation}
    \frac{d\tilde{s}}{dt} = B_l^{3-2q} \left[\lambda + (1-\lambda)\,e^{-t/t_a}\right],
\end{equation}
which decreases monotonically from $B_l^{3-2q}$ at $t=0$ to its asymptotic
value $B_l^{3-2q}\lambda$ as $t \to \infty$. The initial growth rate is
therefore set by $B_l^{3-2q}$ alone, while $\lambda$ and $t_a$ jointly
control how the rate decays toward its long-time value: $t_a$ sets the
timescale over which the transition occurs, and $\lambda$ sets the
magnitude of the surviving long-time rate.

Layer~6 combines the largest value of $B_l$ (13.669) with the shortest
activation time ($t_a = 0.038$~yr), indicating both the fastest initial
spreading and the earliest transition to the long-time regime among all
layers. By contrast, Layers~3, 5, and~9 -- representative of the
remaining, more moderate layers -- show progressively smaller $B_l$
(6.382, 6.149, and 4.865, respectively) and correspondingly less
pronounced initial growth. Because the initial rate scales as
$B_l^{3-2q}$ with $3-2q\approx 2.67$, these differences are amplified: the
initial rate in Layer~6 is roughly 8 and 16 times that of Layers~3 and~9,
respectively.

The activation time $t_a$, which sets the timescale over which the
spreading rate transitions toward its asymptotic value, is longest in
Layers~1 and~2 ($t_a \approx 3.2$--$3.4$~yr), and is broadly similar among
Layers~4, 5, and~9 ($t_a \approx 2.2$--$2.4$~yr). It is shorter in
Layers~3, 7, and~8 ($t_a \approx 1.0$--$1.5$~yr), and drops sharply in
Layer~6, where the transition occurs earliest, at $t_a = 0.038$~yr.

\begin{algorithm}[H]
\caption{Layer-wise large-plume fitting}
\label{alg:sleipner_fit}
\begin{algorithmic}[1]
\Statex \textbf{Input:} Image-derived area, thickness, mobile CO$_2$ volume, equivalent radius, uncertainties, layer onset times, and excluded points.
\Statex \textbf{Output:} Optimal \(q\), fitted layer parameters, weighted \(R^2\), reduced \(\chi^2\), comparison of Models $\mathsf{A}$--$\mathsf{C}$, and fitted radius curves.

\State Load the layer-wise image-derived dataset and apply onset-time shifts.
\State Convert area to equivalent radius and compute the reduced variable \(s\) for each trial \(q\).
\State Propagate uncertainty from area and thickness to \(R\) and \(s\).
\State Fit each layer with Models $\mathsf{A}$, $\mathsf{B}$, and $\mathsf{C}$ using weighted nonlinear least squares.
\State Transform fitted \(s(t)\) back to physical radius \(R(t)\) using the observed volume history.
\State Select \(q\) by maximizing the mean layer-wise weighted \(R^2\) in radius space.
\State Refit all layers at the selected \(q\), tabulate parameters, and plot fitted radii.
\end{algorithmic}
\end{algorithm}

\section{Conclusions}
\label{sec:conclusions}

We have derived a source-driven Hyper--Barenblatt extension of the reduced nonlinear thickness equation for CO$_2$ plume migration and connected its similarity scaling to radial and bipolar spreading geometries. The essential distinction is between the classical Barenblatt solution for conserved mobile volume and the source-fed profile that satisfies an independently prescribed injection flux. For $V_I(s)\propto s^\alpha$, the radial radius-growth exponent is $[1+\alpha(1-q)]/[2(2-q)]$, reducing to one half for constant mobile-volume addition per unit accumulated transport time. In the large-plume bipolar limit the analogous exponent becomes $[1+\alpha(1-q)]/(3-2q)$. The bipolar result follows from the asymptotic transport operator; its source-dependent profile normalization still requires matching to the inner feeder region.

These distinctions also clarify the role of the time-dependent transport prefactor $D_0(t)$. Similarity is controlled by the source history expressed in accumulated time $s(t)=\int_0^tD_0(t')\,dt'$, so constant injection in physical time does not necessarily correspond to $\alpha=1$. Arbitrary image-derived volume histories can be explored using quasi-self-similar radius fits, but they are not exact Hyper--Barenblatt solutions without the compatible source-flux condition.

Applied to published Sleipner seismic images, the reconstruction shows strongly layer-dependent projected areas, mean thicknesses, and separate-phase volumes. The nine layers exchange CO$_2$ with the vertically connected plume system, and decreases in detected layer area do not necessarily represent retraction of the full mobile support. A volume history inferred from each layer therefore need not equal a fraction of the total imposed well rate. The radial and bipolar limits provide contrasting geometrical scalings, but the interpretation of a second bipolar pole at Sleipner requires independent support.

To determine the exponent $q$ of the nonlinear diffusivity, we scanned $q$ over the interval $[0, 1]$. For each fixed $q$, every model was fitted to the data of all layers, and the resulting goodness of fit was averaged over layers to give $R^2_{\mathrm{mean}}(q)$. The exponent $q^\ast$ that maximizes $R^2_{\mathrm{mean}}$ was taken as the best estimate. It was first located on a coarse grid ($\delta q = 0.02$) and then refined on a finer grid ($\delta q = 0.005$) around the coarse optimum. For each model, we report $q^\ast$ together with the corresponding fitted parameters.
The previously obtained fits favor a simple exponential evolution of the effective transport coefficient over the more flexible $q_a$ alternatives for most layers. Their fitted $q\simeq0.165$ remains conditional on the instantaneous-volume approximation and cannot be treated as independently verified by the source-driven theory. Testing its stability requires repeating the fitting with reconstructed source histories, the full bipolar operator, and the corresponding source-compatible thickness profiles.

 From a physical perspective, the fitted value $q\simeq0.165$ suggests that the thickness dependence of the effective diffusivity is close to the classical gravity-current limit ($q=0$, $D\propto h$), with deviations potentially arising from pressure, capillary, and mobility effects. Likewise, the convergence toward $q_a=1$ in eight of the nine layers favors classical exponential relaxation of the effective transport coefficient. These findings suggest that relatively simple transport laws can capture the dominant spreading behavior despite the geological complexity of the reservoir. Nevertheless, the statistical dependence between the reconstructed radius and volume, which share the same area measurements, warrants caution when interpreting the high goodness of fit as evidence of predictive capability.

The practical perspective is a theory-guided interpretation of time-lapse plume maps that separates mobile-volume input, geometrical spreading, and evolving effective transport. Future validation should prioritize independently constrained layer-to-layer CO$_2$ transfer, finite-well source conditions, and time-resolved plume thickness near feeder regions. The same framework can then be used to study how continuing injection connects to post-shut-in redistribution, a distinction directly relevant to interpreting long-term CO$_2$ storage monitoring.

\begin{acknowledgments}
F. Alonso Marraquin thanks Christian Tantardini for valuable scientific discussions.\end{acknowledgments}

\section*{Author Declarations}

\subsection*{Conflict of Interest}
The authors have no conflicts to disclose.

\section*{CRediT authorship contribution statement}

\textbf{F. Alonso Marroquin:} Conceptualization, Methodology, Software, Formal analysis, Investigation, Writing -- original draft, Writing -- review \& editing.

\textbf{F. Foroughirad:} Software, Formal analysis, Investigation, Writing -- original draft, Writing -- review \& editing.

\textbf{M.N. Najafi:} Formal analysis, Writing -- original draft, Writing -- review \& editing.

\section*{Data Availability}
The data that support the findings of this study are available from the corresponding author upon reasonable request.

\bibliographystyle{aipnum4-2}
\bibliography{plume,time_stretching}

\appendix
\section{Bipolar Coordinate Calculations}\label{APP:Bipolar}
In this section we present some details of change od coordinates to the bipolar system. In bipolar coordinates, Eq.~\eqref{eq:effective_pme_stretched_time_source} becomes
\begin{equation}
\frac{\partial h}{\partial s}
=
\frac{1}{\mathcal H^2}
\left[
\frac{\partial}{\partial \tau}
\left(
h^{1-q}\frac{\partial h}{\partial \tau}
\right)
+
\frac{\partial}{\partial \sigma}
\left(
h^{1-q}\frac{\partial h}{\partial \sigma}
\right)
\right]
+
\widehat{\Gamma}_h(\tau,\sigma,s).
\label{eq:PME_bipolar_full_h}
\end{equation}

For the case $h=h(\tau)$, the $\sigma$-derivatives are zero. In this case, multiplying Eq.~\eqref{eq:PME_bipolar_full_h} by $\mathcal H^2$ and integrating over $0\leq\sigma\leq2\pi$ gives
\begin{equation}
\frac{\partial h}{\partial s}\int_0^{2\pi}\mathcal H^2\,d\sigma
=
2\pi\frac{\partial}{\partial\tau}
\left(
h^{1-q}\frac{\partial h}{\partial\tau}
\right)
+
\int_0^{2\pi}\tilde{\Gamma}_h\mathcal H^2\,d\sigma .
\label{eq:bipolar_shell_integral_balance_h}
\end{equation}
This results in
\begin{equation}
\frac{\partial h}{\partial s}
=
\frac{1}{G(\tau)}
\frac{\partial}{\partial\tau}
\left(
h^{1-q}\frac{\partial h}{\partial\tau}
\right)
+
\tilde{\Gamma}_h^{B}(\tau,s),
\label{eq:bipolar_tau_reduced_pme_h2}
\end{equation}
where
\begin{equation}
G(\tau)=\frac{1}{2\pi}\int_0^{2\pi}\mathcal H^2\,d\sigma=\frac{c^2\cosh\tau}{(-\sinh\tau)^3}, \qquad \tau<0,
\label{eq:G_tau_bipolar_appendix}
\end{equation}
and
\begin{equation}
\tilde{\Gamma}_h^{B}(\tau,s)=\frac{1}{2\pi G(\tau)}\int_0^{2\pi}\tilde{\Gamma}_h(\tau,\sigma,s)\mathcal H^2\,d\sigma .
\label{eq:bipolar_shell_source_appendix}
\end{equation}
The factor $G(\tau)$ appears because equal increments of $\tau$ do not sweep equal physical areas. The source term must be averaged with the same area measure.\\ 

For the branch $\tau<0$, the curves $\tau=\mathrm{const.}$ are circles enclosing the injection pole at $(-c,0)$. This is the relevant branch because $\tau\to-\infty$ maps to $x=-c$, while $\tau\to+\infty$ maps to $x=c$.  For two geometric poles at $(-c,0)$ and $(c,0)$, a plume centered initially on the left pole is represented by the negative-$\tau$ branch. The right pole need not correspond to an extraction well in the Sleipner application. These circles are centered on the negative $x$-axis:
\begin{equation}
\left(x-c\coth\tau\right)^2+y^2=\left(\frac{c}{\sinh\tau}\right)^2 .
\label{eq:bipolar_circle}
\end{equation}
Thus the circle center and radius are $x_c=c\coth\tau$ and $r=-c/\sinh\tau$, respectively. Eliminating $\tau$ gives
\begin{equation}
x_c(r)=-\sqrt{c^2+r^2}.
\label{eq:xc_r_relation_appendix}
\end{equation}

\section{Time dependent porous media parameters}\label{APP:TimeDependence}

This appendix summarizes physical mechanisms that introduce time dependence into the prefactor \(D_0(t)\) of the nonlinear diffusivity. The table identifies the affected material factors, the expected direction of change in \(D_0(t)\), and the corresponding activation behavior at plume scale.

The mechanisms summarized in Table~\ref{tab:activation_mechanisms_D0} support the use of a \(q_a\)-exponential activation law for \(D_0(t)\). Exponential activation describes a rapid transition toward a limiting transport state. Algebraic activation describes gradual impairment or enhancement over a broad range of time scales. The logarithmic contribution to the accumulated spreading time arises from the inverse-time case of the \(q_a\)-exponential model and describes persistent slow evolution over the observation window. The reduced formulation can therefore represent impairment, aging, or enhancement through the parameters \(D_0(\infty)\), \(t_a\), and \(q_a\), while preserving the nonlinear-diffusion structure of the plume equation.

\begin{table*}[t]
\caption{Physical mechanisms that can produce time dependence in the effective transport prefactor \(D_0(t)\). The sign of \(D_0(\infty)-D_0(0)\) indicates whether the net plume-scale response is impairment or enhancement.}
\label{tab:activation_mechanisms_D0}
\centering
\scriptsize
\renewcommand{\arraystretch}{1.25}
\begin{tabular}{@{}
p{0.17\textwidth}
p{0.25\textwidth}
p{0.22\textwidth}
p{0.24\textwidth}
@{}}
\toprule
Mechanism
&
Main effect on reduced parameters
&
Effect on \(D_0(t)\)
&
Activation behavior
\\
\midrule

Salt precipitation and near-wellbore drying
&
Reduces permeability by crystallization, pore-throat obstruction, and localized salt accumulation near the injection zone.
&
Usually \(D_0(\infty)<D_0(0)\), corresponding to impaired plume-scale transport capacity.
&
Exponential activation when precipitation approaches a limiting clogged state; algebraic activation when mineral growth or pore-throat obstruction is spatially distributed or incomplete \cite{Nooraiepour2025,Dabrowski2026}.
\\[4pt]

Fines migration, clay swelling, and straining
&
Changes pore-throat accessibility, phase connectivity, and saturation pathways.
&
Usually decreases \(D_0(t)\) at late time, although short-time behavior may be nonmonotone.
&
Algebraic or logarithmic activation for delayed impairment and gradual late-time transport reduction \cite{Tangparitkul2020,Nguyen2024}.
\\[4pt]

Bioclogging and suspended-particle retention
&
Changes permeability, porosity, and effective phase mobility through pore-space occupation and throat blockage.
&
Usually \(D_0(\infty)<D_0(0)\), with transport capacity reduced by pore filling or blockage.
&
Exponential activation when clogging approaches a limiting state; logarithmic or algebraic activation when growth or particle retention is broadly distributed across pore sizes \cite{Peszynska2015}.
\\[4pt]

Stress-sensitive permeability, compaction, and creep aging
&
Acts mainly through permeability--porosity evolution and deformation of pore-throat conductance.
&
Usually \(D_0(\infty)<D_0(0)\), with persistent reduction over reservoir time scales.
&
Algebraic or logarithmic activation for slow mechanical aging, stress-dependent permeability loss, and creep-controlled evolution \cite{Ghabezloo2008,Ghabezloo2009,Roded2018}.
\\[4pt]

Surfactant action and interfacial-tension reduction
&
Changes capillary behavior, displacement efficiency, and relative-permeability pathways.
&
Often \(D_0(\infty)>D_0(0)\) over the active chemical-response interval.
&
Exponential activation when the response approaches a plateau; algebraic activation when the chemical response develops gradually \cite{Sukee2021}.
\\[4pt]

Low-salinity flooding, smart-water effects, and wettability alteration
&
Changes relative permeability, capillary pressure, and mobility partition through brine--rock interaction.
&
Can increase or decrease \(D_0(t)\), depending on the dominant wettability and mobility response.
&
Algebraic activation for cumulative exposure effects; exponential activation when the altered transport state approaches a limiting value \cite{Flovik2015,Kassa2020,Watson2019,Alvarez2025,Sukee2022}.
\\[4pt]

Polymer flooding, selective plugging, polymer retention, and sanding
&
Changes viscosity, relative permeability, accessible pore volume, and flow-path distribution.
&
Can increase \(D_0(t)\) by improving sweep or decrease it through retention, plugging, inaccessible pore volume, or mechanical damage.
&
Enhancement when \(D_0(\infty)>D_0(0)\); impairment when \(D_0(\infty)<D_0(0)\). The activation shape depends on whether the response is rapid, gradual, or persistent over the observation window \cite{Zhong2018,Kokubun2018,Kazidenov2023}.
\\

\bottomrule
\end{tabular}
\end{table*}
 
\section{Image-Based Extraction of Plume Area and Thickness}
\label{app:extraction}
 
This appendix gives the full procedure used to extract plume footprints and
thickness fields from the published figures of Ref.~\cite{Boait2012}. The
interpretation of the derived quantities and a discussion of their
reliability and limitations are given in Section~\ref{sec:extraction}.
 
% ---------------------------------------------------------------------
\subsection{Footprint Segmentation}
\label{app:segmentation}
 
Plume footprints for each of the nine tracked CO$_2$ layers, across six
survey years, were extracted from the composite multi-panel figure by
pixel-level color segmentation. A pixel was classified as plume if any of
its RGB channels fell below a white-background threshold (245/255); all
remaining pixels were treated as background. White regions fully enclosed
by plume pixels were recovered via binary hole-filling prior to area
measurement. Connected-component labeling was then used to identify
individual plume fragments, which were reassembled into a single footprint
per (layer, year) cell according to their position within the figure grid.
Small fragments below a minimum pixel-area threshold were discarded as
anti-aliasing artifacts.
 
Within each filled plume footprint, pixels were divided into three classes:
\emph{colored} pixels, corresponding to direct image values; \emph{dark}
pixels, corresponding mainly to well-marker symbols superimposed on the
plume; and \emph{filled white-hole} pixels, corresponding to enclosed white
regions without direct color information. In the area calculation, the
filled footprint defines the plume support. In the thickness calculation,
the enclosed white pixels are treated as saturated or off-scale plume
pixels in the image-based reconstruction, rather than as background.
 
For the thickness panels, enclosed white pixels were separated from the
background by topological enclosure rather than by proximity to the
bounding box: the non-white pixels of each plume crop were closed with a
$3\times3$ structuring element, and binary hole filling then classified
white pixels inside the filled outline as saturated holes and those outside
as background.

% ---------------------------------------------------------------------
\subsection{Scale-Bar Calibration and Area}
\label{app:scale}
 
Pixel counts were converted to physical area using a pixel-to-kilometer
scale derived from the figure's embedded 1~km scale bar, whose length was
detected automatically from the image. The pixel-to-distance conversion
factor was calculated as
\begin{equation}
    l_{px} = \frac{1\,\text{km}}{N_{bar}},
    \label{eq:pixel-scale}
\end{equation}
where $N_{bar}$ is the pixel length of the scale bar. Plume area was then
computed as
\begin{equation}
    A_{km^2} = N_{px}\, l_{px}^{2},
    \label{eq:area}
\end{equation}
where $N_{px}$ is the filled footprint area in pixels.
 
% ---------------------------------------------------------------------
\subsection{Area Uncertainty Components}
\label{app:area}
 
Area uncertainty is estimated from the pixels for which the plume support
is uncertain,
\begin{equation}
    \sigma_A \;=\; \sqrt{\sigma_{A,\mathrm{bnd}}^{2} + \sigma_{A,\mathrm{cal}}^{2}} \;+\; \sigma_{A,\mathrm{hole}} + \sigma_{A,\mathrm{dot}},
    \label{eq:area_uncertainty}
\end{equation}
where the components are
\begin{subequations}\label{eq:area_unc}
\begin{align}
    \sigma_{A,\mathrm{bnd}}  &= P \, \delta_{\mathrm{px}} \, l_{\mathrm{px}}^{2},
        &&\text{(boundary positional uncertainty)} \label{eq:bnd}\\[4pt]
    \sigma_{A,\mathrm{cal}}  &= \frac{2\,\delta_{\mathrm{px}}}{N_{\mathrm{bar}}}\, A_{\mathrm{km}^{2}},
        &&\text{(scale-bar calibration uncertainty)} \label{eq:cal}\\[4pt]
    \sigma_{A,\mathrm{dot}}  &= P_{\mathrm{dot}} \, \delta_{\mathrm{px}} \, l_{\mathrm{px}}^{2},
        &&\text{(marker-dot boundary allowance)} \label{eq:dot}
\end{align}
\end{subequations}
together with the white-hole interpolation allowance
$\sigma_{A,\mathrm{hole}}$ defined in
Eq.~\eqref{eq:white_hole_confidence_uncertainty} below. Here $P$ is the
plume-fragment perimeter in pixels, $P_{\mathrm{dot}}$ is the perimeter of
the dark marker-dot pixels, and $\delta_{\mathrm{px}}$ is the assumed
one-pixel uncertainty, applied both to the boundary position and to the
reading of the scale-bar length $N_{\mathrm{bar}}$. The factor of 2 in
Eq.~\eqref{eq:cal} arises because the area scales with $l_{\mathrm{px}}^{2}$,
so the fractional error in the scale length is doubled in the area.
 
We assign each filled white-hole pixel a confidence based on its distance to
the nearest colored pixel in the same plume fragment. For a filled
white-hole pixel $m$,
\begin{equation}
    c_m=\operatorname{clip}\left(1-\frac{d_m}{L_h},c_{\min},1\right),
    \qquad
    \sigma_{A,\mathrm{hole}}
    =
    l_{px}^{2}\sum_{m\in \Omega_h }(1-c_m).
    \label{eq:white_hole_confidence_uncertainty}
\end{equation}
Here $c_m$ is the confidence assigned to filled white-hole pixel $m$, $d_m$
is its distance in pixels to the nearest colored pixel, $L_h$ is the
confidence-decay length, $c_{\min}$ is the minimum confidence, and
$\Omega_h$ is the set of filled white-hole pixels. Thus a filled white pixel
adjacent to colored plume data contributes little area uncertainty, while a
filled white pixel far from measured color data contributes a larger
uncertainty allowance.
 
The boundary and scale-bar terms are treated as independent measurement
uncertainties and are combined in quadrature. The white-hole and marker-dot
terms represent interpretation allowances for pixels lacking direct area or
color information and are added linearly.
Algorithm~\ref{alg:area_uncertainty} summarizes the area estimation
procedure, from pixel segmentation and scale-bar calibration to the
propagation of boundary, calibration, white-hole, and marker-dot
uncertainties.
 
\begin{algorithm}[H]
\caption{Plume area extraction and uncertainty}
\label{alg:area_uncertainty}
\begin{algorithmic}[1]
\Statex \textbf{Input:} Multi-panel RGB plume image with plume-layer labels, survey-year labels, and a 1 km scale bar.
\Statex \textbf{Output:} Plume area \(A\), total uncertainty \(\sigma_A\), and uncertainty components for each plume--year cell.
 
\State Detect plume-layer rows, survey-year columns, and scale-bar length.
\State Segment non-white plume pixels and fill enclosed white holes.
\State Remove small fragments and assign connected components to plume--year cells.
\State Classify footprint pixels as colored, dark marker, or filled white-hole pixels.
\State Convert filled plume pixel counts to physical area using the scale-bar calibration.
\State Estimate boundary, scale-bar, white-hole, and marker-dot uncertainty terms.
\State Report \(A\), \(\sigma_A\), and the individual uncertainty components.
\end{algorithmic}
\end{algorithm}
 
% ---------------------------------------------------------------------
\subsection{Color-to-Thickness Calibration}
\label{app:calibration}
 
Colored pixels were converted to an amplitude $a$ by nearest-neighbor color
matching against a reference colorbar sampled directly from the figure. Each
amplitude value was then mapped to a thickness using a piecewise-linear
transform, anchored at ten calibration knots $(a_k, h_k)$,
$k = 0,\dots,9$, read directly from the colorbar
(Table~\ref{tab:calibration-knots}).
\begin{table}[H]
\centering
\caption{Calibration knots used for the amplitude-to-thickness
piecewise-linear transform.}
\label{tab:calibration-knots}
\begin{tabular}{ccc}
\hline
$k$ & $a_k$ (amplitude) & $h_k$ (thickness, m) \\
\hline
0 & $-3.00$ & 9 \\
1 & $-2.54$ & 8 \\
2 & $-2.42$ & 7 \\
3 & $-2.25$ & 6 \\
4 & $-2.00$ & 5 \\
5 & $-1.69$ & 4 \\
6 & $-1.33$ & 3 \\
7 & $-0.92$ & 2 \\
8 & $-0.57$ & 1 \\
9 & $-0.25$ & 0 \\
\hline
\end{tabular}
\end{table}
For an amplitude $a$ falling between two consecutive knots,
$a_k \le a < a_{k+1}$, thickness was obtained by linear interpolation
between the corresponding thickness values $h_k$ and $h_{k+1}$:
\begin{equation}
h = f(a) = h_k + \frac{h_{k+1}-h_k}{a_{k+1}-a_k}\,(a-a_k),
\qquad a_k \le a < a_{k+1}.
\label{eq:calibration}
\end{equation}
A piecewise-linear transform, rather than a single linear fit, was used
because the knots in Table~\ref{tab:calibration-knots} are not evenly
spaced in amplitude: the source colorbar's amplitude-to-thickness
relationship is itself nonlinear, and interpolating locally between
neighboring knots preserves this behavior more accurately than a single
global fit would.
 
% ---------------------------------------------------------------------
\subsection{Interpolation of Saturated and Marker Pixels}
\label{app:interpolation}
 
Saturated and marker pixels lack a direct color reading and were assigned
thickness via inverse-distance-weighted (IDW) interpolation from the $k$
nearest measured pixels in the same panel:
\begin{equation}
\hat{h}_i = \sum_{j=1}^{k} w_{ij}\, h_j,
\qquad
w_{ij} = \frac{(d_{ij}+0.5)^{-1}}{\sum_{j'=1}^{k} (d_{ij'}+0.5)^{-1}},
\label{eq:idw}
\end{equation}
where $d_{ij}$ is the pixel distance between interpolated pixel $i$ and
measured neighbor $j$. Up to eight nearest measured colored pixels are used
for this interpolation. Saturated-pixel estimates were additionally floored
at the physical scale maximum (9~m), consistent with their off-scale
status. If a component contained fewer than three measured colored pixels,
no interpolation was possible: enclosed white-hole pixels were assigned the
9~m floor with a fixed uncertainty of 30\% of that value (2.7~m), and dark
marker pixels were excluded from the filled thickness field.
 
% ---------------------------------------------------------------------
\subsection{Per-Pixel Thickness Uncertainty}
\label{app:pixel-unc}
 
Each pixel's thickness estimate carries an associated uncertainty, computed
differently depending on whether the pixel was directly measured or
interpolated.
 
\begin{itemize}
\item \textbf{Measured pixels.} For pixels with a direct color reading,
thickness uncertainty originates from ambiguity in the color-matching step.
For a given pixel, several nearby entries on the reference colorbar may lie
within an adaptive tolerance of its best color match, so a single pixel
color can plausibly correspond to a small range of amplitude values rather
than one exact value. The resulting amplitude-level ambiguity,
$\sigma_{a,i}$, is taken as half the amplitude range spanned by these
near-tied colorbar entries, with a small floor applied to reflect the
colorbar's own finite pixel resolution and avoid reporting zero ambiguity
for an apparently unambiguous match.
 
This amplitude uncertainty is then converted to thickness units via the
local slope of the calibration curve (Eq.~\eqref{eq:calibration}): where
the curve is steep, a small amplitude ambiguity corresponds to a large
thickness uncertainty, while where the curve is shallow, the same ambiguity
has little effect on the resulting thickness estimate:
\begin{equation}
\sigma_{h,i} =
\left|
\frac{h_{k+1}-h_k}{a_{k+1}-a_k}
\right| \sigma_{a,i},
\quad a_i \in [a_k, a_{k+1}).
\label{eq:delta-measured}
\end{equation}
The simplified expression $\sigma_{a,i}/(a_{k+1}-a_k)$ is valid here only
because adjacent thickness knots differ by exactly 1~m.
 
\item \textbf{Interpolated pixels.} For saturated and marker pixels, whose
thickness is instead estimated from nearby measured pixels via IDW
interpolation (Eq.~\eqref{eq:idw}), uncertainty depends on two factors: how
much the contributing neighbors disagree with one another, and how
uncertain those neighbors' own measurements are. Neighbors that agree
closely and are themselves well constrained yield a more confident
interpolated estimate; neighbors that disagree, or that are individually
uncertain, yield a less confident one. These two contributions are combined
in quadrature and then inflated by the distance to the nearest directly
measured pixel, $d_{i,\min}$, reflecting the fact that interpolation
becomes less reliable the farther a pixel lies from any real measurement:
\begin{equation}
\sigma_{h,i} = \left(1+\frac{d_{i,\min}}{5}\right)
\sqrt{s_i^2 + \overline{\sigma}_{h,i}^{\,2}},
\label{eq:sigma-interp}
\end{equation}
where
\begin{equation}
s_i^2 = \sum_{j=1}^{k} w_{ij}\left(h_j-\hat h_i\right)^2,
\qquad
\overline{\sigma}_{h,i} = \sum_{j=1}^{k} w_{ij}\,\sigma_{h,j}
\label{eq:sigma-interp-terms}
\end{equation}
are, respectively, the weighted dispersion of the $k$ contributing
neighbors' thicknesses about the interpolated estimate $\hat h_i$, and
their weighted-mean uncertainty. The multiplying factor
$\left(1+d_{i,\min}/5\right)$ increases the final uncertainty for pixels
located farther from directly measured data.
\end{itemize}
 
% ---------------------------------------------------------------------
\subsection{Panel-Level Standard Error}
\label{app:se}
 
Panel mean thickness $\bar h$ was computed as the pixel mean over the
filled field. Its standard error combines uncertainty propagated from the
individual pixel-level estimates with a correction for spatial
autocorrelation. The propagated contribution from pixel-level
uncertainties is
\begin{equation}
SE_{\mathrm{prop}}
=
\frac{\sqrt{\sum_{i=1}^{n}\sigma_{h,i}^2}}{n},
\label{eq:se-prop}
\end{equation}
where $n$ is the number of valid pixels in the filled thickness field.
 
To correct for spatial autocorrelation, an effective sample size
$N_{\text{eff}}$ was estimated, representing the number of spatially
independent observations effectively contained in a panel of $n$ pixels.
This requires a correlation length $L_{\text{corr}}$: the characteristic
distance beyond which pixel values become approximately uncorrelated.
$L_{\text{corr}}$ was estimated from an empirical semivariogram of the
measured pixels, taken as the distance at which pairwise dissimilarity
reaches 63\% of its asymptotic (sill) value, a standard convention for
defining the correlation range of a semivariogram. The effective sample
size is then
\begin{equation}
N_{\text{eff}} = \max\left(1,\frac{n}{\pi L_{\text{corr}}^{2}}\right),
\label{eq:n-eff}
\end{equation}
which scales down the raw pixel count by the approximate area over which
neighboring pixels are mutually correlated. The spatial contribution to the
standard error follows the usual form, but uses $N_{\text{eff}}$ in place of
the raw pixel count $n$:
\begin{equation}
SE_{\text{spatial}} = \frac{s}{\sqrt{N_{\text{eff}}}},
\label{eq:se-spatial}
\end{equation}
where $s$ is the pixel-to-pixel standard deviation of thickness within the
panel. This spatial term is combined in quadrature with the propagated
pixel-level uncertainty, $SE_{\mathrm{prop}}$, to give the total standard
error on the panel mean:
\begin{equation}
    SE = \sqrt{SE_{\mathrm{prop}}^{2} + SE_{\mathrm{spatial}}^{2}}.
    \label{eq:se-total}
\end{equation}
 
Algorithm~\ref{alg:thickness_uncertainty} summarizes the sequence of steps
used to extract the plume thickness field and its pixel-wise uncertainty
from the color-mapped plume images.
 
\begin{algorithm}[H]
\caption{Plume thickness extraction and uncertainty}
\label{alg:thickness_uncertainty}
\begin{algorithmic}[1]
\Statex \textbf{Input:} Cropped RGB plume panel and sampled amplitude--thickness colorbar.
\Statex \textbf{Output:} Filled thickness field \(h\), pixel uncertainty field \(\sigma_h\), mean thickness \(\bar h\), and standard error \(SE\).
 
\State Classify pixels as colored, enclosed white-hole, dark marker, or background.
\State Convert colored pixels to thickness by nearest-color matching and colorbar interpolation.
\State Assign measured-pixel uncertainty from local colorbar ambiguity.
\State Interpolate enclosed white-hole and dark marker pixels from nearby colored pixels.
\State Assign interpolated-pixel uncertainty from neighbor spread, neighbor uncertainty, and distance.
\State Assemble the filled thickness and uncertainty fields over the plume mask.
\State Compute \(\bar h\), spatial variability, effective sample size, and \(SE\).
\end{algorithmic}
\end{algorithm}
 
% ---------------------------------------------------------------------
\subsection{Pooling Across Components and Years}
\label{app:pooling}
 
Multi-component panels and cross-year aggregates were combined by
pixel-count weighting, rather than inverse-variance weighting. For
components $m=1,\dots,M$,
\begin{equation}
    \bar h_{\mathrm{pool}}
    =
    \frac{\sum_{m=1}^{M}n_m\bar h_m}{\sum_{m=1}^{M}n_m},
    \qquad
    SE_{\mathrm{pool}}
    =
    \frac{\sqrt{\sum_{m=1}^{M}n_m^2SE_m^2}}{\sum_{m=1}^{M}n_m}.
    \label{eq:component_pooling}
\end{equation}
Here $n_m$, $\bar h_m$, and $SE_m$ are the pixel count, mean thickness, and
standard error of component $m$. The pooled standard deviation combines the
within-component variance and the between-component variation through the
law of total variance. The same pixel-count weighted pooling is used for
overall per-layer summaries across survey years.
 
% ---------------------------------------------------------------------
\subsection{Representative Extraction Pipeline Diagnostics}
\label{app:diagnostics}
 
\begin{figure*}[t]
\centering
\includegraphics[width=\textwidth]{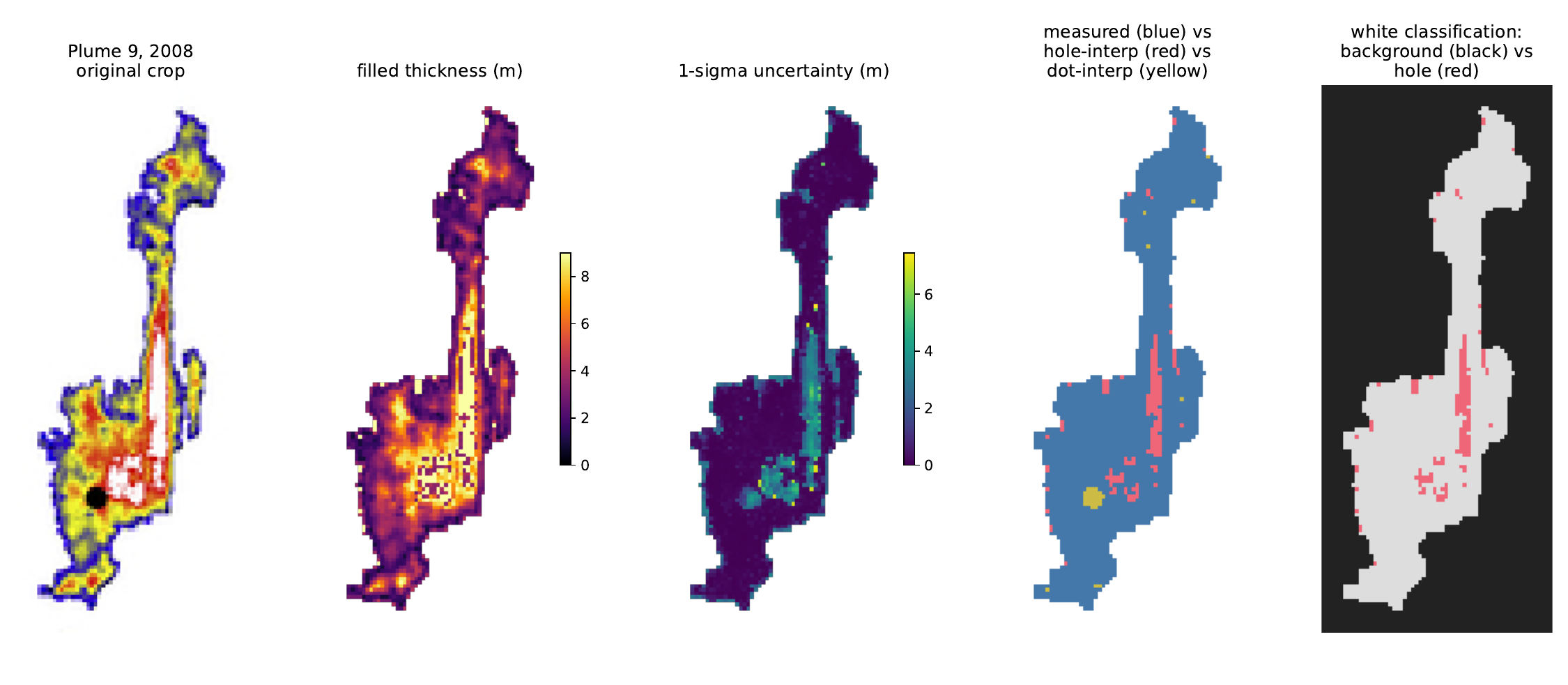}
\caption{Extraction diagnostics for one representative panel, shown as
(left to right) the original cropped panel, the reconstructed thickness
field (Eqs.~\eqref{eq:calibration} and \eqref{eq:idw}), the propagated
$1\sigma$ uncertainty (Eqs.~\eqref{eq:delta-measured} and
\eqref{eq:sigma-interp}), per-pixel source classification
(measured / hole-interpolated / marker-interpolated), and white-pixel
classification into background vs.\ topologically enclosed holes.
\textbf{Plume 9, 2008}, showing both hole-interpolation (saturated region,
red) and marker-interpolation (well-location dot, yellow), with visibly
elevated uncertainty in the interpolated interior relative to directly
measured pixels.}
\label{fig:qc-diagnostics}
\end{figure*}

The fraction of each panel's area derived from interpolation, as opposed to
direct measurement, was retained as a data-completeness diagnostic.
Extraction quality was further verified visually via diagnostic figures
showing the reconstructed thickness field, per-pixel uncertainty, source
classification, and background/hole segmentation for representative panels
(Fig.~\ref{fig:qc-diagnostics}).
 
Figure~\ref{fig:qc-diagnostics} illustrates the extraction pipeline applied
to a representative panel (Plume~9, 2008), shown as five side-by-side
views. The leftmost panel shows the original cropped figure region,
including the plume's color-coded thickness fill and the small dark
well-marker symbols overlaid on it. The second panel shows the
reconstructed thickness field after color-to-thickness calibration and
interpolation (Eqs.~\eqref{eq:calibration} and \eqref{eq:idw}), while the
third panel shows the corresponding per-pixel uncertainty
(Eqs.~\eqref{eq:delta-measured} and \eqref{eq:sigma-interp}); uncertainty
is visibly higher near plume boundaries and within the small, spatially
disconnected fragment at bottom left, consistent with the increased
uncertainty expected for interpolated and edge pixels. The fourth panel
classifies each pixel by data source (directly measured in blue,
hole-interpolated in red, or marker-interpolated in yellow), confirming
that the large majority of the panel derives from direct measurement, with
interpolation confined to a small saturated region and the scattered
well-marker locations. The fifth panel shows the white-pixel classification
underlying the area extraction of Appendix~\ref{app:segmentation},
distinguishing genuine background (black) from enclosed holes (red) that
were reassigned to the plume interior; the latter appear only as narrow
gaps where the plume's two main lobes nearly pinch together, correctly
identified as artifacts of the color-scale threshold rather than true gaps
in the plume. This panel was selected as a representative example because
its plume geometry is spatially discontinuous, comprising two connected
lobes and one separate fragment, allowing visual confirmation that
segmentation, interpolation, and hole classification all perform correctly
on a non-trivial, multi-component shape.

\section{Uncertainty of the normalized displacement}
\label{app:error_propagation}

Uncertainties on $\Pi_X$ were propagated to first order, treating the centroid
and area errors as independent.

\subsection{Centroid and displacement}
Each centroid coordinate was assigned an uncertainty of $\delta_c = 1$~px,
i.e.\ $\sigma_c = \delta_c\, s$, where $s$ (km\,px$^{-1}$) is the image scale
from the 1~km scale bar. Each displacement component is a difference of two
centroids (at $t$ and $t_0$), whose errors are assumed independent and equal:
\begin{equation}
  \sigma_{\Delta x}^{2} = \sigma_c^{2} + \sigma_c^{2}
  \;\Rightarrow\;
  \sigma_{\Delta x} = \sigma_{\Delta y} = \sqrt{2}\,\sigma_c \equiv \sigma_{\Delta}.
\end{equation}
Propagating through $\Delta X = \sqrt{\Delta x^2+\Delta y^2}$ gives
\begin{equation}
  \sigma_{\Delta X}^{2}
  = \left(\frac{\Delta x}{\Delta X}\right)^{2}\sigma_{\Delta}^{2}
  + \left(\frac{\Delta y}{\Delta X}\right)^{2}\sigma_{\Delta}^{2}
  = \sigma_{\Delta}^{2},
\end{equation}
so the error on the displacement magnitude does not depend on its direction.

\subsection{Equivalent radius}
The area uncertainty $\sigma_A$ is defined in Appendix~\ref{app:area}
(Eq.~\eqref{eq:area_uncertainty}) and has four contributions: the outline
position $\sigma_{A,\mathrm{bnd}}$, the scale-bar calibration
$\sigma_{A,\mathrm{cal}}$, the filled white holes $\sigma_{A,\mathrm{hole}}$,
and the well-marker dots $\sigma_{A,\mathrm{dot}}$.

The calibration term is a systematic error that rescales all lengths by the
same factor. A fractional scale error $\varepsilon$ multiplies both
$|\Delta\mathbf{X}|$ and $R_{eq}$ by $(1+\varepsilon)$, so it cancels in the
dimensionless ratio $\Pi_X$. For $\Pi_X$ the area uncertainty is therefore
Eq.~\eqref{eq:area_uncertainty} without $\sigma_{A,\mathrm{cal}}$:
\begin{equation}
  \sigma_{A,\Pi} \;=\; \sigma_{A,\mathrm{bnd}} + \sigma_{A,\mathrm{hole}}
  + \sigma_{A,\mathrm{dot}}.
  \label{eq:area_uncertainty_Pi}
\end{equation}
Since $R_{eq}\propto\sqrt{A}$,
\begin{equation}
  \sigma_{R_{eq}} = \frac{R_{eq}}{2}\,\frac{\sigma_{A,\Pi}}{A}.
\end{equation}

\subsection{Combined uncertainty}
Treating the centroid and area errors as independent,
\begin{equation}
  \sigma_{\Pi_X}
  = \Pi_X \sqrt{\left(\frac{\sigma_{\Delta}}{\Delta X}\right)^{2}
  + \left(\frac{\sigma_{R_{eq}}}{R_{eq}}\right)^{2}}.
\end{equation}
At $t_0$, $\Pi_X = 0$ by construction and no error bar is drawn.

\subsection{Limitations}
\begin{itemize}
  \item The $\pm 1$~px uncertainties are assumed, not measured.
  \item All points of a layer share the 1999 reference centroid, so errors at
        different times are not independent; this correlation is not
        propagated between points.
  \item Correlations between centroid and area, which come from the same
        segmentation, are neglected.
  \item The first-order approximation becomes unreliable when
        $\Delta X$ is comparable to $\sigma_{\Delta}$:
        $\Delta X$ is a non-negative magnitude, so noise biases it
        upward and the symmetric error bar can extend below zero.
\end{itemize}
\end{document}